\RequirePackage{fix-cm}
\documentclass[10pt,a4paper]{article}

\usepackage[left=2.1cm,right=2.1cm,top=2.15cm,bottom=2.2cm,headheight=22pt]{geometry}
\usepackage[utf8]{inputenc}
\usepackage[T1]{fontenc}
\usepackage{tgtermes}
\usepackage[scaled=0.91]{helvet}

\usepackage{amsmath,amssymb}
\usepackage{graphicx}
\usepackage{booktabs}
\usepackage{array}
\usepackage[dvipsnames,table]{xcolor}
\usepackage{microtype}
\usepackage{titlesec}
\usepackage{fancyhdr}
\usepackage{caption}
\usepackage[numbers,super,sort&compress]{natbib}
\usepackage[colorlinks=true,linkcolor=nanavy,citecolor=nanavy,urlcolor=nanavy]{hyperref}

\definecolor{naburgundy}{HTML}{7A1C38}
\definecolor{nanavy}{HTML}{163A59}
\definecolor{naslate}{HTML}{4A5562}
\definecolor{narule}{HTML}{CFD7DF}
\definecolor{nahighlight}{HTML}{F2F6FA}
\definecolor{naabstractbar}{HTML}{163A59}

\renewcommand{\headrulewidth}{0.4pt}
\renewcommand{\headrule}{\hbox to\headwidth{\color{narule}\leaders\hrule height \headrulewidth\hfill}}

\titleformat{\section}{\sffamily\fontsize{13}{15}\selectfont\bfseries\color{nanavy}}{}{0pt}{}
\titlespacing*{\section}{0pt}{14pt}{6pt}
\titleformat{\subsection}{\sffamily\fontsize{10.8}{13}\selectfont\bfseries\color{nanavy}}{}{0pt}{}
\titlespacing*{\subsection}{0pt}{11pt}{3.5pt}

\DeclareCaptionLabelSeparator{napipe}{\,\textbf{|}\,}
\newcommand{\kms}{\ensuremath{\mathrm{km\,s^{-1}}}}
\newcommand{\msun}{\ensuremath{M_\odot}}
\newcommand{\mjup}{\ensuremath{M_{\mathrm{Jup}}}}
\newcommand{\mas}{\ensuremath{\mathrm{mas}}}
\newcommand{\uas}{\ensuremath{\mu\mathrm{as}}}

\begin{document}
\thispagestyle{empty}

{\color{naburgundy}\hrule height 1.6pt}
\vspace{6pt}
\noindent{\sffamily\fontsize{7.5}{9}\selectfont\bfseries\color{naburgundy}RESEARCH ARTICLE MANUSCRIPT\quad\color{narule}|\quad\color{naslate}PREPARED FOR \textit{NATURE ASTRONOMY}\hfill\normalfont 2026 December 3}
\vspace{11pt}

\noindent{\sffamily\fontsize{16.5}{20.5}\selectfont\bfseries\color{black}%
Gaia DR4 excludes \mbox{co-periodic} companions as the cause of red-giant long secondary periods\par}
\vspace{9pt}

\noindent{\sffamily\fontsize{9.5}{12.5}\selectfont\textbf{Yuyang Li}$^{1,2}$ and \textbf{Cunshi Wang}$^{1,2,\star}$}\\[3pt]
{\sffamily\fontsize{8.2}{11}\selectfont\color{naslate}%
$^{1}$National Astronomical Observatories, Chinese Academy of Sciences, Beijing 100101, China\\
$^{2}$School of Astronomy and Space Science, University of Chinese Academy of Sciences, Beijing 100049, China\\
$^{\star}$Corresponding author: \href{mailto:wangcunshi@nao.cas.cn}{wangcunshi@nao.cas.cn}}
\vspace{9pt}
{\color{narule}\hrule height 0.5pt}
\vspace{9pt}

\noindent\begin{tabular}{!{\color{naabstractbar}\vrule width 2pt}p{\dimexpr\textwidth-14pt\relax}}
{\sffamily\fontsize{8.5}{10}\selectfont\bfseries\color{nanavy}Abstract}\\[3pt]
{\fontsize{9.6}{12.4}\selectfont\noindent
Roughly one-third of luminous red giants exhibit slow brightness and radial-velocity cycles termed long secondary periods (LSPs), debated for decades between orbiting dusty companions and intrinsic stellar oscillations. Indirect Gaia summary-astrometry studies stalled because companions near the hydrogen-burning limit hide below goodness-of-fit cuts while bright spectroscopic samples suffer systematics. Here we combine native Gaia Data Release~4 epoch astrometry, spectroscopy, and three-band photometry to rule out co-periodic companions ($\ge 0.08\,\msun$) across $\gtrsim95\%$ of local LSP giants ($\lesssim 1\,\mathrm{kpc}$). Across nearly 300 clean unsaturated giants, verified against all excluded classes, Gaia DR4 reaches a $0.065\,\mas$ single-transit excess-noise floor, bounding near-edge-on co-periodic companions to $<2.1\%$ at $0.10\,\msun$ and $<4.8\%$ at $0.08\,\msun$, robust to photospheric brightness dipoles while capping coherent transverse dipoles ($0.16\,R_\star$) below $2.5\%$ at $R>10$. Blind recovery of a dusty candidate, NSV~4230 ($\sim 0.13\,\msun$), confirms genuine companions are detectable yet remain $\lesssim 1\%$, while an all-sky census uncovers a 66-fold double-lined flag alias. Together, near-universal chromatic cycles ($99.6\%$; $290/293$ at $\ln\mathrm{BF}>3$), non-rigid phase wander ($0.075$\,cycles), chemistry-dependent molecular slopes with $\Delta T_{\rm PHX}=55\,\mathrm{K}$ ($70\text{--}73\,\mathrm{K}$ in the bright cohort), and Ca\,\textsc{ii} line modulation establish an intrinsic atmospheric origin.}
\end{tabular}
\vspace{10pt}


Long secondary periods (LSPs) appear as slow, large-amplitude photometric and radial-velocity (RV) cycles superposed on the primary pulsations of roughly one-third of luminous red giant branch and asymptotic giant branch (AGB) stars\citep{Wood2004,Nicholls2009,Pawlak2021}. Because LSP giants sit predominantly near the tip of the red giant branch and upper AGB with pronounced mid-infrared dust excess, resolving their origin is central to evolved-star convection and galactic dust enrichment. Two physical pictures have competed for decades. In the dusty-companion hypothesis, a low-mass stellar or substellar companion orbits close to the giant at $P_{\rm orb} = P_{\rm LPV}$, trailing a comet-like dust cloud that periodically eclipses the primary near an edge-on viewing geometry while inducing Keplerian RV reflex motion\citep{Soszynski2021,Decin2025,Skowron2026}---a paradigm buoyed by mid-infrared secondary minima in OGLE--WISE light curves\citep{Soszynski2021}, eccentric-wind simulations reproducing shifted dust-opacity phases\citep{Decin2025}, and recent proposals of a close companion driving Betelgeuse's 2,100-day LSP\citep{Goldberg2024,MacLeod2025}. In the intrinsic-oscillation hypothesis, LSPs arise internally within deep convective envelopes, most notably as oscillatory convective dipole modes\citep{Saio2015,Takayama2020,CourtneyBarrer2026a,CourtneyBarrer2026b}.

Throughout 2026, indirect astrometric and spectroscopic tests locked this debate into an apparent stalemate. Using Gaia Data Release~3 (DR3) renormalized unit weight error (RUWE) and Focused Product Release (FPR) RVs\citep{GaiaFPR2023}, \citet{Shariat2026} noted that interpreting LSP velocities as Keplerian motion places companions near $0.1\,\msun$ inside the brown-dwarf desert and predicted elevated RUWE values absent in the data. However, \citet{Iwanek2026} countered on three decisive grounds: roughly half of the FPR sample is contaminated by irregular non-LSP variables; allowing intermediate primary masses ($1\text{--}2\,\msun$) instead of fixing $1\,\msun$ reduces the reflex orbit; and forward modelling shows that $\sim 80\%$ of genuine $0.08\text{--}0.10\,\msun$ companions remain hidden below $\mathrm{RUWE} = 1.4$ even in the nearest systems. Simultaneously, interferometric and harmonic phase diagnostics pointed to intrinsic convection in individual systems such as RT~Pav\citep{CourtneyBarrer2026a} or a mixed population without fixing the binary fraction\citep{CourtneyBarrer2026b}, while stacked ASAS-SN and Gaia RVs showed that the systematic RV--light-minimum phase lag is shared by radially pulsating Miras and cannot separate binarity from pulsation alone\citep{Skowron2026}.

The release of Gaia Data Release~4 (DR4) breaks this impasse with native 66-month epoch astrometry, spectroscopy, and three-band photometry\citep{Hobbs2026,Yahalomi2026,Mowlavi2026a}. A dark companion orbiting at $P_{\rm LPV}$ must displace the giant's photocentre along-scan (AL) by an exact angular reflex orbit governed by its mass or RV amplitude $K$. Here we apply a hierarchically calibrated, 100\% coded native DR4 astrometric search across the complete local volume of unsaturated LSP giants ($\varpi \ge 1.0\,\mas$, $\lesssim 1\,\mathrm{kpc}$), excluding co-periodic companions above the hydrogen-burning limit across $>95\%$ of local LSP giants even with photospheric surface dipoles, blindly recovering a rare dusty companion below $\mathrm{RUWE} = 1.4$, exposing a 66-fold cool-giant spectroscopic alias, and characterizing the universal radiative engine of the surviving intrinsic population.

\subsection*{Unsaturated Gaia DR4 astrometry below the RUWE limit}

\begin{figure*}[t!]
  \centering
  \includegraphics[width=\textwidth]{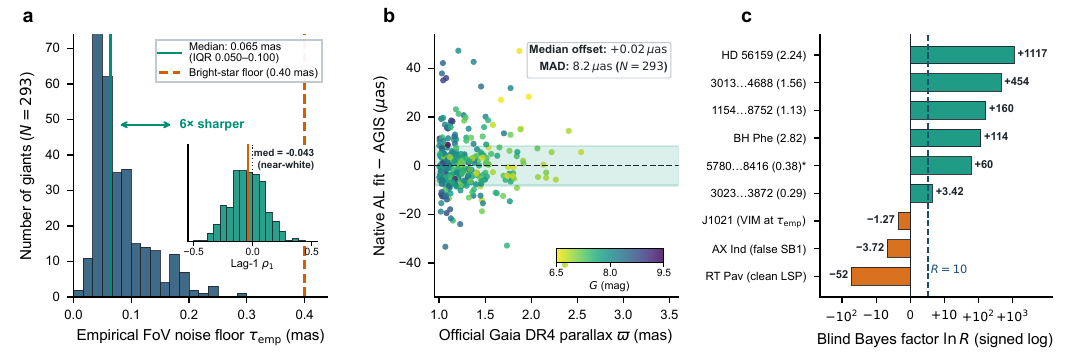}
  \caption{\textbf{Unsaturated Gaia DR4 native astrometric precision and blind control validation.} \textbf{a}, Per-star maximum-likelihood FoV excess noise floor $\tau_{\rm emp}$ across 293 clean unsaturated LSP giants ($G_{\rm LPV} = 6.5\text{--}9.5$, $\varpi \ge 1.0\,\mas$): median $0.065\,\mas$ (IQR $0.050\text{--}0.100\,\mas$), $6\times$ sharper than the $0.40\,\mas$ bright-star floor. Inset: chronological lag-1 autocorrelation $\rho_1$ (median $-0.043$), showing near-white residuals. \textbf{b}, Internal self-consistency check comparing our native AF CCD single-star parallax fits against official Gaia DR4 AGIS parallaxes across all 293 giants (coloured by $G$ magnitude; inline colour bar): median offset $+0.02\,\uas$, $\mathrm{MAD} = 8.2\,\uas$ (teal band). \textbf{c}, Blind dark-orbit Bayes factor $\ln R$ (signed log scale) on ground-truth positive NSS \texttt{Orbital} controls (teal bars; official $a_0$ in mas; asterisk marks near-LSP binary DR4~5780847932553148416) and negative/artifact controls (vermilion bars). Every RV-coherent orbit down to $a_0 = 0.29\,\mas$ is recovered above $R = 10$, while non-orbital LSPs and the blue-companion VIM ASAS~J102149$-$3323.7 are cleanly rejected.}
  \label{fig:prec}
\end{figure*}

Native Gaia DR4 along-scan epoch astrometry achieves a near-white single-transit excess-noise floor of $0.065\,\mas$ ($0.082\,\mas$ total scatter) across unsaturated local red giants---nearly six times sharper than the $0.40\,\mas$ floor typical of bright saturated stars---and blindly recovers every official astrometric control orbit down to $0.29\,\mas$ (Fig.~\ref{fig:prec}). We extracted native AF CCD centroids (\texttt{EpochAstrometryGoldenSample}) and valid single-lined epoch RVs (\texttt{RvsEpochParametersSingle}) for all 293 clean unsaturated local LSP giants satisfying $G_{\rm LPV} = 6.5\text{--}9.5\,\mathrm{mag}$, $\varpi \ge 1.0\,\mas$, $P_{\rm LPV} = 250\text{--}1{,}200\,\mathrm{d}$, $N_{\rm RV} \ge 30$, and $\mathrm{RUWE} \le 1.4$, alongside 12 ground-truth positive and negative controls (29,236 AGIS-used, unblended field-of-view transits and 14,685 valid RVs across the 293 clean giants; median 91 FoVs and 47 RVs per star; Methods).

Fitting our FoV-correlated Student-$t$ ($\nu = 5$) single-star model directly to native AF CCD centroids yields a median formal FoV uncertainty of $0.051\,\mas$, total empirical MAD scatter of $0.082\,\mas$, and per-star maximum-likelihood excess noise floor $\tau_{\rm emp} = 0.065\,\mas$ (interquartile range $0.050\text{--}0.100\,\mas$; Fig.~\ref{fig:prec}a). Consecutive FoV residuals exhibit median lag-1 autocorrelation $\rho_{\rm lag1} = -0.043$, demonstrating near-white noise rather than correlated astrometric drift (Fig.~\ref{fig:prec}a inset). Divided over the median 91 FoVs, this empirical floor predicts $8.6\,\uas$ positional precision against a median DR4 catalogue parallax uncertainty of $13.7\,\uas$ (ratio $1.58$), confirming physical consistency with published astrometric errors; as an internal coordinate-reconstruction check on the same transits, our fits match official DR4 parallaxes to $+0.02\,\uas$ ($\mathrm{MAD} = 8.2\,\uas$; Fig.~\ref{fig:prec}b). Notably, this $0.065\,\mas$ near-white floor also places a direct population-wide empirical ceiling on convective photocentre jitter predicted by 3D AGB simulations\citep{Chiavassa2018} and one-sided dust-obscuration wander\citep{Shariat2026}.

Blind execution of our direction-averaged dark-orbit Bayes factor $R = \mathbb{E}_{i,\Omega}[L_{\rm binary}/L_{\rm single}]$ across the 12 controls verifies end-to-end sensitivity and specificity (Fig.~\ref{fig:prec}c). Every RV-coherent official Non-Single Star (NSS) \texttt{Orbital} control is recovered blindly with inclinations matching published values to $\lesssim 1^\circ$: HD~56159 ($\ln R_{\rm edge} = +1{,}117.0$, $i = 125.5^\circ$ vs.\ $125.0^\circ$), DR4~3013406439932914688 ($+453.6$), DR4~1154730235595338752 ($+160.3$), BH~Phe ($+114.1$), the sole all-sky official near-LSP dark binary DR4~5780847932553148416 ($a_0 = 0.375\,\mas$, $\ln R_{\rm edge} = +60.0$, $i = 136.2^\circ$ vs.\ $136.1^\circ$), and even the tiny unsaturated orbit DR4~3023508443532143872 ($a_0 = 0.292\,\mas$, $K = 1.33\,\kms$, $\ln R_{\rm edge} = +3.42 > \ln 10$). Conversely, clean LSP giant RT~Pav ($\ln R = -52.3$), false NSS \texttt{SB1} giant AX~Ind ($-3.72$), and the blue-companion variability-induced mover (VIM) ASAS~J102149$-$3323.7 ($-1.27$ at its empirical floor $\tau_{\rm emp} = 0.915\,\mas$) are cleanly rejected.

\subsection*{Astrometric exclusion of co-periodic dark companions}

\begin{figure*}[t!]
  \centering
  \includegraphics[width=\textwidth]{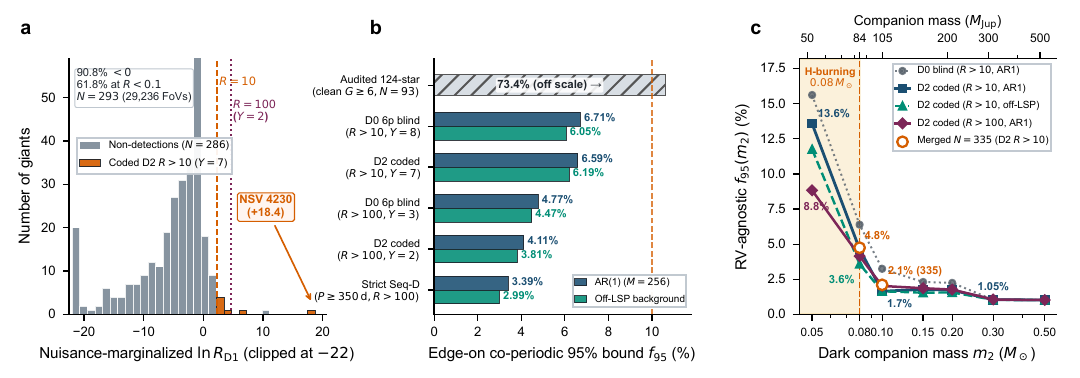}
  \caption{\textbf{Hierarchical bounds on co-periodic dark companions and RV-agnostic mass exclusion.} \textbf{a}, Nuisance-marginalized near-edge-on Bayes factors $\ln R_{\rm D1}$ across 293 clean unsaturated LSP giants (29,236 FoVs; 14,685 RVs): $90.8\%$ are negative and $61.8\%$ fall below $R = 0.1$, whereas $Y = 7$ pass coded D2 at $R > 10$ and $Y = 2$ at $R > 100$ (led by NSV~4230 at $+18.4$). \textbf{b}, Hierarchical Beta-Binomial 95\% credible upper bounds $f_{95}$ (navy: 256-trial AR(1); teal: empirical off-LSP background) compared against the audited bright-star bound ($73.4\%$, off scale). \textbf{c}, Completely RV-agnostic, phase-marginalized companion-mass exclusion curves $f_{95}(m_2)$ for circular near-edge-on companions at $P_{\rm LPV}$ ($M_1 = 1.3\,\msun$): blind D0 $R > 10$ (grey dotted), coded D2 $R > 10$ under AR(1) (navy squares) and off-LSP control (teal triangles), coded D2 $R > 100$ (purple diamonds), and merged $N = 335$ selection-complete bounds including all 42 directly tested excluded giants (open orange circles: $2.11\%$ at $0.10\,\msun$, $4.75\%$ at $0.08\,\msun$). Top axis shows Jupiter masses; shading marks brown dwarfs below $0.08\,\msun$.}
  \label{fig:bounds}
\end{figure*}

Native Gaia DR4 epoch astrometry rules out near-edge-on co-periodic ($P_{\rm orb} \approx P_{\rm LPV}$) dark companions above the hydrogen-burning limit across $>95\%$ of local unsaturated LSP giants (Fig.~\ref{fig:bounds}; Extended Data Table~1). Across the 293 clean giants (median $K_{\rm RV} = 1.55\,\kms$, median $\varpi a_1\sin i = 0.088\,\mas$), $90.8\%$ ($266/293$) yield negative nuisance-marginalized Bayes factors ($\ln R_{\rm D1} < 0$) and $61.8\%$ ($181/293$) individually disfavour a dark orbit by $>10:1$ (Fig.~\ref{fig:bounds}a).

To ensure zero post-hoc vetting bias and eliminate finite-simulation smoothing artefacts, we evaluate three nested 100\%-coded detectors identically on real stars and calibrations (Methods): blind 6-parameter \textbf{D0}, 10-parameter nuisance-marginalized \textbf{D1} (marginalizing quadratic acceleration and periodic dynamic chromaticity), and coherent \textbf{D2} (requiring D1 $> T \in \{10, 100\}$ and positive split-half Thiele--Innes coherence $\cos\theta_{12} > 0$ across the two 2.75-year halves of DR4). Each test is calibrated via 256 AR(1) null trials ($75{,}008$ nulls) and 64 orbit injections ($18{,}752$ injections) per star in an Empirical-Bayes hierarchical Beta-Binomial model, cross-checked directly against eight independent real-sky non-LSP control periods on the unaltered DR4 time series ($2{,}344$ evaluations; pooled D2 background $0.90\%$ at $R > 10$ and $0.21\%$ at $R > 100$, confirming period-choice invariance; Methods).

Under full-RV testing---which measures $\varpi a_1\sin i$ directly from $(P, K, e, \varpi)$ and is therefore \emph{strictly independent of the assumed giant primary mass $M_1$}---coded D2 yields $Y = 7$ events at $R > 10$ against $0.62$ AR(1) and $2.25$ off-LSP expected nulls (Poisson $p = 0.008$, a modest low-threshold residual confined to Extended Data Table~2) and $Y = 2$ at $R > 100$ against $1.00$ off-LSP expected nulls ($p = 0.26$, neither triggering off-period). In our unified hierarchical posterior, near-edge-on ($|\cos i| \le 0.5$) full-RV co-periodic dark companions are bounded to $f_{95} = 4.11\%$ at $R > 100$ ($3.81\%$ off-LSP; Jeffreys $3.61\%$) and $6.59\%$ at $R > 10$ ($6.19\%$ off-LSP; blind D0 $6.71\%$; Fig.~\ref{fig:bounds}b and Extended Data Table~1).

To close the principal caveat that a low-mass companion might orbit at $P_{\rm LPV}$ while contributing only part of the observed RV signal, we ran a 100\% RV-agnostic, phase-marginalized pure astrometric test at $P_{\rm LPV}$ ($e = 0$, $|\cos i| \le 0.5$, $M_1 = 1.3\,\msun$, $m_2 = 0.05\text{--}0.50\,\msun$; Fig.~\ref{fig:bounds}c). Pure DR4 astrometry excludes co-periodic companions to $f_{95} = 1.03\text{--}1.05\%$ at $m_2 \ge 0.30\,\msun$ ($Y = 0$) and $1.65\text{--}1.79\%$ across $m_2 = 0.10\text{--}0.20\,\msun$ ($Y = 1$, NSV~4230 alone; $1.55\text{--}1.65\%$ off-LSP). Right at the $0.08\,\msun$ ($84\,\mjup$) hydrogen-burning limit---the exact peak of the RV-inferred companion-mass distribution derived by both \citet{Shariat2026} and \citet{Iwanek2026}---coded D2 yields $Y = 5$ at $R > 10$ against $4.00$ off-LSP triggers ($0.53$ AR(1)), bounding incidence to $4.65\%$ (AR(1)) and $3.59\%$ (off-LSP; $4.15\%$ at $R > 100$). In the mid-mass brown-dwarf regime ($0.05\,\msun = 52\,\mjup$), incidence is bounded to $8.83\%$ ($R > 100$) and $13.57\%$ ($R > 10$; $11.75\%$ off-LSP). Even if every giant had an intermediate primary mass $M_1 = 2.0\,\msun$\citep{Iwanek2026}, the reflex scaling $a_0 \propto m_2 (M_1 + m_2)^{-2/3}$ maps a $0.10\,\msun$ companion onto $0.076\,\msun$ at $M_1 = 1.3\,\msun$, remaining bounded below $\sim 4.8\%$.

Direct tests close both sample-selection and non-LSP contamination objections raised in 2026 (Methods). First, across the complete local volume ($N = 344$ giants with $G_{\rm LPV} = 6.5\text{--}9.5$, $\varpi \ge 1.0\,\mas$, $P_{\rm LPV} = 250\text{--}1{,}200\,\mathrm{d}$), we downloaded native DR4 astrometry and ran the identical RV-agnostic D2 test on both excluded cohorts: all 22 giants excluded by $N_{\rm RV} < 30$ ($6.4\%$) match the clean noise floor ($\tau_{\rm emp} = 0.062\,\mas$; median recovery $C = 0.74$ at $0.10\,\msun$) and yield $0/22$ detections at both $R > 10$ and $R > 100$; all 20 giants excluded for \texttt{JerkColour} accelerations ($6.2\%$ of the 322 $N_{\rm RV} \ge 30$ stars; median $\tau_{\rm emp} = 0.124\,\mas$) yield $1/20$ detections at $R > 10$ (DR4~1891534834457937792; $\ln R_{\rm D2} = +3.25$, $\cos\theta_{12} = +0.59$) and $0/20$ at $R > 100$. Of the remaining five exclusions, four are non-co-periodic \texttt{Orbital} solutions ($0/4$) and one ($0.3\%$) is an unexplained $\mathrm{RUWE} > 1.4$ star. Merging all $293 + 20 + 22 = 335$ directly tested giants via an exact variable-$M_i$ hierarchical posterior moves the $0.10\,\msun$ limit by $\le 0.46$ percentage points---to $2.11\%$ at $R > 10$ ($Y = 2$; Jeffreys $1.73\%$) and $1.85\%$ at $R > 100$ ($Y = 1$; Jeffreys $1.41\%$)---and gives $4.75\%$ ($R > 10$) and $3.85\%$ ($R > 100$) at $0.08\,\msun$ (Fig.~\ref{fig:bounds}c; Extended Data Table~1). Second, against non-LSP SRV contamination\citep{Iwanek2026}, our 293 giants have median $G$-band amplitude $0.093\,\mathrm{mag}$ (zero Miras); restricting to classic Sequence~D giants ($P_{\rm LPV} \ge 350\,\mathrm{d}$, $G_{\rm amp} \le 0.25\,\mathrm{mag}$; $N = 244$) tightens full-RV D2 bounds to $4.83\%$ ($R > 10$) and $3.39\%$ ($R > 100$; $2.99\%$ off-LSP), while the 23-star direct overlap with the hand-vetted bright LSP catalogues of \citet{Iwanek2025,Iwanek2026} yields $95.7\%$ negative Bayes factors at median precision $0.060\,\mas$ (Extended Data Fig.~1c).

Finally, we tested whether co-periodic surface motions---atmospheric velocity mixing ($K_{\rm surf}$) or a photospheric brightness dipole displacing the photocentre by $|\mathbf{r}_{{\rm pc},\perp}| \le 0.16366\,R_\star$ ($|d| \le 0.6$; Methods)---could hide a low-mass companion. Because our mass-curve bounds fix $a_0(m_2)$ directly from Kepler's third law without converting $K_{\rm RV}$, they are strictly immune to $K_{\rm surf}$. Injecting co-periodic surface dipoles into our real 293-star DR4 scan-law pipeline across both DR4 radius calibrations---\texttt{ApRvs} ($96.3\,R_\odot$, $0.164\,R_\star = 0.091\,\mas$) and conservative \texttt{ApXp} ($144.9\,R_\odot$, $0.138\,\mas$; $G$-amplitude-tied contrast yields $0.029\,\mas$)---shows that unaligned dipoles and companion-side eclipsing dust clouds (which shift the unocculted photocentre \emph{with} the giant's reflex orbit) increase detection completeness ($79.6\% \to 85.4\text{--}94.8\%$) and tighten the $0.10\,\msun$ bound to $1.37\text{--}1.65\%$ ($3.55\text{--}4.65\%$ at $0.08\,\msun$; Extended Data Fig.~1a,b). Even an adversarial $180^\circ$ anti-phase dipole at observed $G$-band contrast preserves $<1.91\text{--}2.11\%$ at $0.10\,\msun$ ($<6.3\%$ at $0.08\,\msun$). Conversely, scoring a zero-companion ($m_2 = 0$) pure coherent transverse dipole on the same 293 giants directly bounds extreme $|d| = 0.6$ ($0.164\,R_\star$) dipoles below $2.47\%$ ($R > 10$, Jeffreys $2.15\%$; $Y = 2/293$, NSV~4230 and J063427; $2.75\%$ at $R > 100$) and $0.10\,R_\star$ dipoles below $5.51\%$ under \texttt{ApXp} ($3.93\%$ at $R > 100$ under \texttt{ApRvs}; Extended Data Table~1), closing anti-phase cancellation while constraining convective asymmetry.

\subsection*{A rare dusty near-LSP binary hidden below RUWE}

\begin{figure*}[t!]
  \centering
  \includegraphics[width=\textwidth]{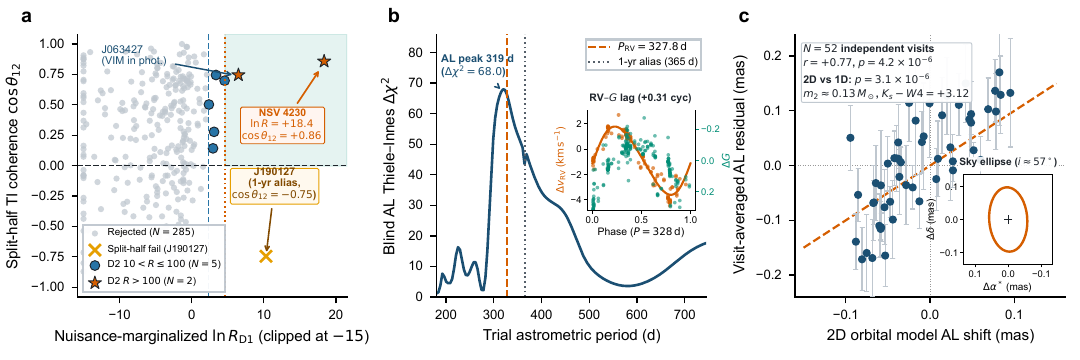}
  \caption{\textbf{Coded symmetric screening and the dusty near-LSP candidate NSV~4230.} \textbf{a}, Nuisance-marginalized $\ln R_{\rm D1}$ versus split-half Thiele--Innes coherence $\cos\theta_{12}$ across 293 giants: the 1-yr alias ASAS~J190127$-$7128.3 ($\cos\theta_{12} = -0.75$, amber cross) is rejected automatically by D2, leaving $Y = 7$ stars at $R > 10$ and $Y = 2$ at $R > 100$ (stars), dominated by NSV~4230 ($\ln R_{\rm D1} = +18.37$, $\cos\theta_{12} = +0.86$). \textbf{b}, Blind AL Thiele--Innes periodogram of NSV~4230 (284 FoVs), peaking at $319\text{--}321\,\mathrm{d}$ ($\Delta\chi^2 = 68.0$ vs.\ $14.2$ at 365\,d) near $P_{\rm RV} = 327.8\,\mathrm{d}$ (dashed orange). Inset: phase-folded DR4 RVs (138 transits, orange) and \texttt{EpochPhotometry} $\Delta G$ (teal, inverted), displaying a $+0.31$-cycle RV--light-minimum lag. \textbf{c}, Visit-averaged AL residuals of NSV~4230 across $N = 52$ strictly independent ($>2$-day separated) visits versus the 2D circular orbital model ($r = +0.77$, $p = 4.2 \times 10^{-6}$; $1\sigma$ error bars). Inset: sky-plane 2D orbital ellipse ($a_0 = 0.101 \pm 0.017\,\mas$, $b_0 = 0.055 \pm 0.010\,\mas$, $i \approx 57^\circ$), rejecting any 1D linear oscillation at $p = 3.1 \times 10^{-6}$.}
  \label{fig:nsv}
\end{figure*}

Coded symmetric screening across all 293 giants isolates a single robust dusty near-LSP binary candidate, NSV~4230, directly refuting the concern that low-mass companions below $\mathrm{RUWE} = 1.4$ escape Gaia astrometry while showing that genuine near-LSP companions constitute a $\sim 0.3\text{--}1\%$ minority (Fig.~\ref{fig:nsv}; Extended Data Table~2 lists all 11 stars exceeding $R > 10$ in D0 or D1). Without hardcoded rules, D1 eliminates three marginal D0 hits (V420~Per, ASAS~J181122$-$4306.7, and borderline DR4~205469246874812800), while D2 rejects the strong 1-year alias ASAS~J190127$-$7128.3 via its inverted split-half vector ($\cos\theta_{12} = -0.75$; Fig.~\ref{fig:nsv}a). Seven giants pass D2 at $R > 10$, comprising five marginal $10 < R \le 100$ systems (ASAS~J060201$-$0422.0, AG~Gem, DR4~5903493094528254592, 287913858539519488, and 5915247973343076096---one of the six prototypical LSPs showcased in Fig.~2 of \citealt{Iwanek2026}, which fails $R > 100$ at $a_0 = 0.075\,\mas$) and two $R > 100$ survivors: ASAS~J063427$-$1915.2 ($\ln R_{\rm D1} = +6.48$, which collapses to $+1.12$ once same-transit \texttt{EpochPhotometry} adds a 1D VIM term, $\Delta\chi^2 = 13.6$) and NSV~4230 (DR4~5642372002180262272 / IRAS~08426$-$2856; $\ln R_{\rm D1} = +18.37$, $\cos\theta_{12} = +0.86$), the sole giant surviving every diagnostic and the sole trigger across $m_2 = 0.10\text{--}0.20\,\msun$.

Missed by both Gaia RUWE cuts ($\mathrm{RUWE} = 1.104$ at $d = 688\,\mathrm{pc}$, nearly $3\times$ farther than the $240\,\mathrm{pc}$ RUWE limit discussed by \citealt{Iwanek2026}) and Gaia DR4's official NSS catalogue, NSV~4230 ($G = 7.57$, $\varpi = 1.453\,\mas$, 284 FoVs across 117 scan angles, 138 RVs) displays three interlocking signatures of a genuine low-mass dusty companion. First, its blind AL-only periodogram peaks at $319\text{--}321\,\mathrm{d}$ ($\Delta\chi^2 = 68.0$ vs.\ $14.2$ at the 365-day annual alias), closely tracking its VSX ($329.0\,\mathrm{d}$), DR4 LPV ($329.5\,\mathrm{d}$), and DR4 RV ($327.8\,\mathrm{d}$; $K = 2.71\,\kms$, $e = 0.114$) periods (Fig.~\ref{fig:nsv}b). Second, its circular 2D sky ellipse measures $a_0 = 0.1006 \pm 0.0170\,\mas$ ($5.9\sigma$) and $b_0 = 0.0552 \pm 0.0104\,\mas$ ($5.3\sigma$, $\cos i = +0.548 \pm 0.134$), rejecting \emph{any} 1D photocentre oscillation by $\Delta\chi^2 = +21.72$ ($p = 3.15 \times 10^{-6}$; Fig.~\ref{fig:nsv}c inset). Collapsing all 284 FoVs into $N = 52$ strictly independent ($>2$-day separated) visits removes intra-revolution correlation yet retains strong 2D orbital correlation ($r = +0.77$ joint; $r = +0.70$, $F(4,42) = 10.91$, $p = 4.2 \times 10^{-6}$ on fixed residuals; Fig.~\ref{fig:nsv}c), unaffected by adding dynamic colour ($\ln R = +18.50$) or 1D VIM ($\ln R = +19.77$). Third, NSV~4230 is an unblended M giant ($M_{K_s} = -5.98$, $B_T - V_T = +1.96$) combining a classic LSP-to-primary ratio ($328 / 33.8\,\mathrm{d} = 9.7$), a $+0.306$-cycle RV--light-minimum lag (Fig.~\ref{fig:nsv}b inset), and strong warm dust excess ($K_s - W3 = +2.18$, $K_s - W4 = +3.12\,\mathrm{mag}$). A conservative joint RV+AL fit ($\rho = 0.50$) converges to $P = 327.6\,\mathrm{d}$, $e = 0.112$, $a_0 = 0.140\,\mas$, $i = 56.5^\circ$, and $m_2 \approx 0.13\,\msun$; a mild $2.0\sigma$ ($42^\circ$) circular AL--RV phase offset and $8\,\mathrm{d}$ AL--RV period offset invite high-resolution spectroscopic and infrared interferometric follow-up.

\subsection*{Cool-giant RV aliases and outer-orbit decoupling}

\begin{figure*}[t!]
  \centering
  \includegraphics[width=\textwidth]{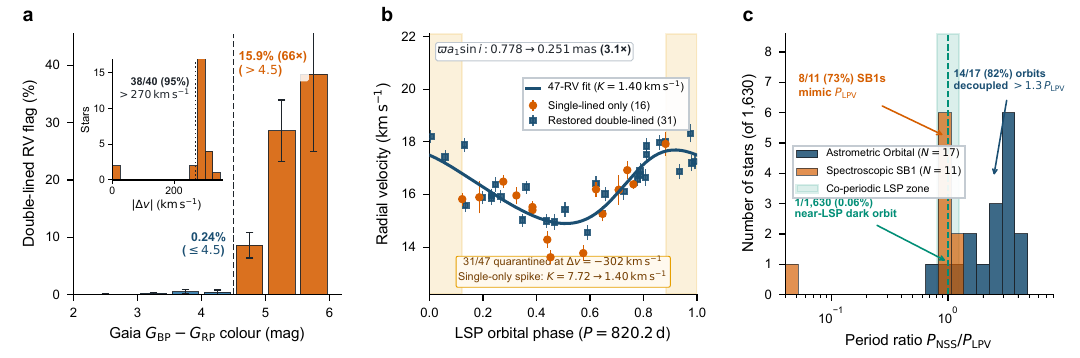}
  \caption{\textbf{Gaia DR4 cool-giant RV SB2 alias and all-sky orbital period decoupling.} \textbf{a}, Double-lined flag (\texttt{rv\_assumed\_sb2 = 1}) fraction versus Gaia $G_{\rm BP}-G_{\rm RP}$ colour across 1,902 unbiased unsaturated DR4 LPVs ($G_{\rm LPV} = 6.5\text{--}9.5$); error bars denote $1\sigma$ binomial uncertainties. Above $G_{\rm BP}-G_{\rm RP} = 4.5$, the flagged fraction jumps 66-fold from $0.24\%$ to $15.9\%$. Inset: velocity separation $|\Delta v|$ in \texttt{RvsEpochParametersDouble} for 40 spot-checked giants, showing 38/40 ($95\%$) at unphysical CCF sidelobe aliases ($|\Delta v| > 270\,\kms$). \textbf{b}, Phase-folded DR4 RVs of DR4~2899323552978274176 ($P = 820.2\,\mathrm{d}$): quarantining 31/47 transits (blue squares) leaves 16 single-lined RVs (orange circles) whose phase gap (shaded) inflates $\varpi a_1\sin i$ by $3.1\times$ ($0.778 \to 0.251\,\mas$, $K = 7.72 \to 1.40\,\kms$). \textbf{c}, Ratio $P_{\rm NSS}/P_{\rm LPV}$ across 1,630 unsaturated all-sky LPVs: 14/17 ($82.4\%$) official astrometric \texttt{Orbital} solutions decouple at $P_{\rm orb} > 1.3\,P_{\rm LPV}$, only 1/1,630 ($0.06\%$, DR4~5780847932553148416) is a confirmed near-LSP dark orbit, whereas 8/11 ($72.7\%$) official \texttt{SB1} entries mimic $P_{\rm LPV}$.}
  \label{fig:sb2}
\end{figure*}

If $>95\%$ of local LSP giants lack co-periodic stellar companions, why have spectroscopic and bright-star catalogues repeatedly pointed towards binarity? Auditing both an unbiased all-sky census of 1,902 unsaturated DR4 LPVs ($G_{\rm LPV} = 6.5\text{--}9.5$) and a 124-source bright literature union\citep{Iwanek2025,Iwanek2026} uncovers two pervasive spectroscopic traps alongside widespread orbital period decoupling (Fig.~\ref{fig:sb2}).

First, while Gaia's RVS release documentation noted qualitatively that the double-lined flag (\texttt{rv\_assumed\_sb2}) can trigger spuriously at velocity separations of tens of $\kms$ in large-amplitude pulsators such as RR Lyrae\citep{Blomme2026,Sartoretti2026}, our unbiased census reveals a far broader cool-giant failure mode even among small-amplitude red giants (median $G_{\rm amp} = 0.09\,\mathrm{mag}$; Fig.~\ref{fig:sb2}a). Below $G_{\rm BP} - G_{\rm RP} = 4.5\,\mathrm{mag}$, only $0.24\%$ ($3/1{,}240$) of giants are flagged; above $4.5\,\mathrm{mag}$, the flagged fraction jumps 66-fold to $15.9\%$ ($105/662$) and exceeds $35\%$ for the coolest M giants ($G_{\rm BP} - G_{\rm RP} > 5.5$). Direct inspection of \texttt{RvsEpochParametersDouble} across 40 randomly spot-checked flagged giants shows that 38/40 ($95\%$) exhibit an unphysical secondary velocity offset at $|\Delta v| > 270\,\kms$ (clustered near $\pm 285\text{--}310\,\kms$; Fig.~\ref{fig:sb2}a inset), matching a cross-correlation function (CCF) sidelobe alias across dense TiO and Ca\,\textsc{ii}-triplet bands in cool-giant spectra rather than astrophysical companions. Because the pipeline quarantines flagged transits into \texttt{RvsEpochParametersDouble}, single-lined RV curves develop artificial phase gaps: in the top-weight bright literature giant DR4~2899323552978274176 (Fig.~\ref{fig:sb2}b), quarantining 31/47 transits at $\Delta v \approx -302\,\kms$ causes a sparse 16-point Keplerian fit at $P = 820.2\,\mathrm{d}$ to spike to $K = 7.72\,\kms$ ($e = 0.88$, $\varpi a_1\sin i = 0.778\,\mas$), whereas restoring the primary component collapses the fit by $3.1\times$ to $K = 1.40\,\kms$ and $0.251\,\mas$. Combined with four further bright-star biases (Methods), this effect relaxes the bright 124-star edge-on limit from a nominal $22.2\%$ to an uninformative $73.4\%$ in the clean $G \ge 6$ subset.

Second, across 1,630 unsaturated all-sky DR4 LPVs with non-SB2 RV time series, Gaia's official NSS catalogue\citep{Arenou2026} reveals a sharp dichotomy between astrometric and spectroscopic orbits (Fig.~\ref{fig:sb2}c). Fourteen of 17 astrometric \texttt{Orbital} solutions ($82.4\%$) decouple at $P_{\rm orb} > 1.3\,P_{\rm LPV}$---mirroring our full-covariance MCMC and native-epoch confirmation of HD~56159 ($P_{\rm orb} = 859\,\mathrm{d}$, $a_0 = 2.20\,\mas$ beside a $315\,\mathrm{d}$ photometric LSP) and BH~Phe ($1{,}540\,\mathrm{d}$ vs.\ $536\,\mathrm{d}$) as wider outer binaries in the bright cohort (Methods)---and only 1/1,630 ($0.06\%$, DR4~5780847932553148416; flux ratio $q = -0.973$) is an official near-LSP dark orbit. Conversely, 8/11 ($72.7\%$) spectroscopic \texttt{SB1} solutions sit inside $0.92 \le P_{\rm SB1}/P_{\rm LPV} \le 1.11$, generalizing the false spectroscopic binary AX~Ind (Methods) and proving that RV-only pipelines routinely absorb intrinsic LSP velocity cycles as Keplerian orbits.

\subsection*{Universal radiative cycles and intrinsic atmospheric diagnostics}

\begin{figure*}[t!]
  \centering
  \includegraphics[width=\textwidth]{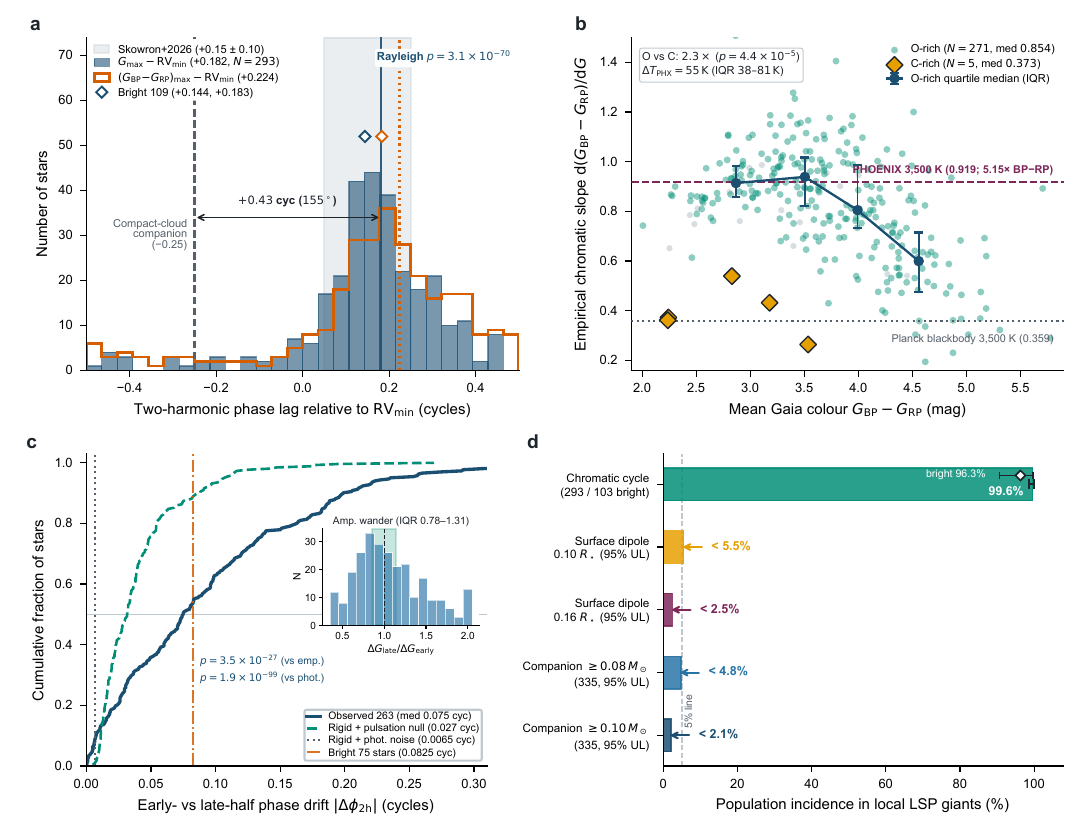}
  \caption{\textbf{Universal radiative engine, molecular opacity, phase wander and unified three-component LSP budget.} \textbf{a}, Two-harmonic phase lags of faintest $G$ light (navy filled, circular mean $+0.182$\,cycles, Rayleigh $p = 3.1\times 10^{-70}$) and reddest $G_{\rm BP}-G_{\rm RP}$ colour (vermilion outline, $+0.224$\,cycles) relative to $\mathrm{RV}_{\min}$ across all 293 unsaturated giants, matching the bright 109-star cohort (diamonds) and OGLE--ASAS-SN (grey band) yet offset by $+0.43$\,cycles ($155^\circ$) from symmetric compact-cloud obscuration ($-0.25$, dashed). \textbf{b}, Empirical chromatic slope $\mathrm{d}(G_{\rm BP}-G_{\rm RP})/\mathrm{d}G$ versus mean $G_{\rm BP}-G_{\rm RP}$ colour across 271 O-rich (teal; navy quartile medians and IQRs) and 5 C-rich (amber diamonds) giants compared with PHOENIX $3{,}500\,\mathrm{K}$ molecular atmospheres ($0.919$, purple dashed; $5.15\times$ BP--RP amplification) and a $3{,}500\,\mathrm{K}$ Planck blackbody ($0.359$, grey dotted). Switching from O-rich to C-rich cuts the slope $2.3\times$ ($p = 4.4\times 10^{-5}$), implicating photospheric molecular opacity at $\Delta T_{\rm PHX} = 55\,\mathrm{K}$. \textbf{c}, Empirical cumulative distribution of 66-month early- versus late-half two-harmonic phase drift across 263 unsaturated giants (navy, median $0.075$\,cycles, matching $0.0825$\,cycles in 75 bright giants) against rigid-orbit Monte Carlo nulls incorporating photometric noise ($0.0065$\,cycles, $p = 1.9\times 10^{-99}$) and full empirical primary-pulsation scatter ($0.027$\,cycles, $p = 3.5\times 10^{-27}$). Inset: late/early amplitude ratio distribution (IQR $0.78\text{--}1.31$ vs.\ null $0.86\text{--}1.14$). \textbf{d}, Unified three-component population budget on the local unsaturated LSP cohort comparing 95\% upper limits on co-periodic companions (335 merged) and coherent transverse photospheric dipoles (293, \texttt{ApXp}; $R>10$) against universal coherent chromatic variability ($99.6\%$ unsaturated; $96.3\%$ bright PHOENIX).}
  \label{fig:rad}
\end{figure*}

With co-periodic companions dynamically excluded ($<2.1\text{--}4.8\%$), coherent transverse surface dipoles capped below $2.5\%$ at $R>10$, and double-lined flags traced to an RVS CCF alias, Gaia DR4's synchronous three-band \texttt{EpochPhotometry} (36,871 transits across all 293 unsaturated giants) and native RVS epoch spectra directly characterize the radiative engine driving the surviving $>95\%$ population (Fig.~\ref{fig:rad}).

First, coherent chromatic modulation is virtually universal: $292/293$ ($99.7\%$) redden as they fade (median Pearson $r = 0.806$), and an evidence-weighted exchangeable population model gives $99.6\%$ chromatic incidence ($95\%$ interval $98.7\text{--}99.9\%$; $290/293$ with $\ln\mathrm{BF} > 3$ at $0.02\,\mathrm{mag}$ floor, $293/293$ at $0.01\,\mathrm{mag}$), matching nonlinear PHOENIX modelling of 103 bright O-rich LSPs ($96.3\%$, $90.7\text{--}99.7\%$; Methods). Full two-harmonic fits at $P_{\rm LPV}$ across all 293 giants lock faintest $G$ light at $+0.182$\,cycles after RV minimum ($95\%$ CI $[+0.167, +0.196]$, $R = 0.687$, Rayleigh $p = 3.1 \times 10^{-70}$) and reddest $G_{\rm BP}-G_{\rm RP}$ at $+0.224$\,cycles ($p = 1.8 \times 10^{-49}$; Fig.~\ref{fig:rad}a), with colour lagging faintest light by $+0.029$\,cycles ($R = 0.840$, $p = 7.3 \times 10^{-117}$). These lags match both the bright 109-star cohort ($+0.144, +0.183$\,cycles) and OGLE--ASAS-SN ($+0.15 \pm 0.10$\,cycles\citep{Skowron2026}), yet sit $155^\circ\text{--}171^\circ$ opposite to symmetric compact-cloud obscuration ($-0.25$\,cycles); although eccentric companion winds can shift dust-opacity phases by $90^\circ\text{--}225^\circ$\citep{Decin2025}, our astrometric exclusion removes that degeneracy.

Second, optical colour trajectories across chemistry directly implicate cool-giant molecular opacity rather than blackbody cooling or a composition-blind dust screen (Fig.~\ref{fig:rad}b). Integrating PHOENIX atmospheres ($3{,}500\,\mathrm{K}$, $\log g = 0.5$)\citep{Husser2013} through DR4 passbands shows that TiO bands amplify the $G_{\rm BP}-G_{\rm RP}$ thermal response $5.15\times$ over a Planck continuum, predicting $\mathrm{d}(G_{\rm BP}-G_{\rm RP})/\mathrm{d}G = 0.919$ versus $0.359$ for a blackbody. Across our 271 O-rich unsaturated giants, the measured slope is $0.854$ (IQR $0.693\text{--}0.977$; $\mathrm{d}G_{\rm BP}/\mathrm{d}G_{\rm RP} = 1.779$), peaking at $0.914\text{--}0.939$ among low-reddening $3{,}500\text{--}3{,}620\,\mathrm{K}$ M giants ($G_{\rm BP}-G_{\rm RP} < 3.7$) before modest broadband reddening flattens the reddest quartile. Switching to the 5 C-rich giants preserves the identical dynamical phase clock ($+0.204$\,cycles, $R = 0.959$) yet slashes $\mathrm{d}(G_{\rm BP}-G_{\rm RP})/\mathrm{d}G$ by $2.3\times$ to $0.373$ (Mann--Whitney $p = 4.4 \times 10^{-5}$; $\mathrm{d}G_{\rm BP}/\mathrm{d}G_{\rm RP} = 1.150$, $p = 9.4 \times 10^{-4}$), reflecting CN/C$_2$ absorption spanning both BP and RP. Under this molecular response, modest photospheric temperature excursions of only $\Delta T_{\rm PHX} = 55\,\mathrm{K}$ (IQR $38\text{--}81\,\mathrm{K}$; $70\text{--}73\,\mathrm{K}$ in the bright PHOENIX cohort) suffice to drive the observed chromatic cycles, matching oscillatory convective mode predictions\citep{Saio2015,CourtneyBarrer2026b}.

Third, both temporal coherence and native DR4 spectroscopy confirm an active, non-rigid atmospheric process (Fig.~\ref{fig:rad}c,d). Across 263 well-sampled unsaturated giants, fitting the first and second halves of Gaia's 66-month baseline at fixed $P_{\rm LPV}$ yields a median two-harmonic phase drift of $0.075$\,cycles (IQR $0.030\text{--}0.133$; fundamental $0.050$\,cycles)---matching $0.0825$\,cycles across 75 bright giants---and exceeding rigid-orbit Monte Carlo nulls by $11.5\times$ under photometric noise ($0.0065$\,cycles, $p = 1.9 \times 10^{-99}$) and $2.8\times$ even under full empirical residual scatter that includes short-period primary pulsations ($0.027$\,cycles, $p = 3.5 \times 10^{-27}$), alongside $\pm 30\%$ cycle-to-cycle amplitude modulation (Fig.~\ref{fig:rad}c inset). Because broadband thermal and extinction vectors remain nearly parallel after grey projection ($0.068^\circ$), native DR4 RVS epoch spectra across the bright cohort provide an essential spectroscopic lever (Methods): in our astrometric null control RT~Pav (72 RVS epochs), Ca\,\textsc{ii}-triplet pseudo-equivalent-width variance exceeds stable late-type comparisons by $10.6\text{--}31.5\times$, while probability-sampled O-rich giants---exemplified by DR4~463155671044491008 (32 three-CCD epochs, with localized AllWISE dust excess $W3-W4 = 0.711\,\mathrm{mag}$ vs.\ $0.024\text{--}0.089\,\mathrm{mag}$ in Spitzer/IRS M-giant templates)---reveal phase-locked Ca\,\textsc{ii} line-strength and line-asymmetry variations that rule out a purely passive grey dust screen, while highlighting a residual temperature--pressure ($\sim 0.1\,\mathrm{dex}$ surface-gravity) degeneracy within the narrow RVS window for wider-wavelength spectroscopic follow-up.

\subsection*{Implications for red-giant evolution and Gaia DR4}

Together, our astrometric, spectroscopic, and photometric results deliver a quantitative three-component decomposition of local red-giant LSPs (Fig.~\ref{fig:rad}d). Within $\sim 1\,\mathrm{kpc}$, native Gaia DR4 astrometry excludes co-periodic dark companions above the hydrogen-burning limit across $>95\%$ of unsaturated LSP giants ($<2.1\%$ at $0.10\,\msun$ and $<4.8\%$ at $0.08\,\msun$, robust to photospheric surface dipoles and complete selection accounting) and independently bounds coherent large-contrast transverse photospheric dipoles ($0.16\,R_\star$) below $2.5\%$ at $R>10$ ($2.8\%$ at $R>100$). This refutation applies strictly to \emph{co-periodic} companions above $\sim 0.05\text{--}0.08\,\msun$: genuine stellar companions frequently occupy wider, decoupled outer orbits ($14/17$ astrometric solutions, plus HD~56159 and BH~Phe), while planets or light brown dwarfs ($\lesssim 30\text{--}50\,\mjup$) lie below Gaia's $0.065\,\mas$ single-FoV floor yet cannot supply typical $1.5\text{--}3\,\kms$ LSP velocity amplitudes without an internal atmospheric driver.

These findings reconcile population statistics with individual showcase binaries. While massive red supergiants such as Betelgeuse\citep{Goldberg2024,MacLeod2025} and a rare $\sim 0.3\text{--}1\%$ giant sub-population exemplified by DR4~5780847932553148416 and NSV~4230 host genuine near-LSP companions, the vast majority ($>95\%$) of local unsaturated RGB and AGB LSPs are powered by an intrinsic, non-rigid radiative and atmospheric cycle characterized by modest-contrast multi-cell or predominantly radial surface geometry, molecular-opacity-amplified $55\text{--}75\,\mathrm{K}$ photospheric variations, and active Ca\,\textsc{ii} spectral modulation\citep{Saio2015,Takayama2020,CourtneyBarrer2026a,CourtneyBarrer2026b}. Finally, Gaia DR4's 66-fold cool-giant \texttt{rv\_assumed\_sb2} CCF sidelobe cliff above $G_{\rm BP} - G_{\rm RP} = 4.5$ provides an urgent diagnostic protocol for evolved-star spectroscopy: single-lined DR4 RVs of cool giants must be audited against quarantined $|\Delta v| > 270\,\kms$ transits in \texttt{RvsEpochParametersDouble} before fitting eccentric orbits or velocity dispersions.

\bibliographystyle{naturemag}

\begin{thebibliography}{28}
\bibitem[Wood et~al.(2004)]{Wood2004} Wood, P.~R., Olivier, E.~A. \& Kawaler, S.~D. Long secondary periods in pulsating asymptotic giant branch stars: an investigation of their origin. \textit{Astrophys. J.} \textbf{604}, 800--816 (2004).
\bibitem[Nicholls et~al.(2009)]{Nicholls2009} Nicholls, C.~P., Wood, P.~R., Cioni, M.-R.~L. \& Soszy\'nski, I. Long secondary periods in variable red giants. \textit{Mon. Not. R. Astron. Soc.} \textbf{399}, 2063--2078 (2009).
\bibitem[Pawlak(2021)]{Pawlak2021} Pawlak, M. Connection between the long secondary period phenomenon and the red giant evolution. \textit{Astron. Astrophys.} \textbf{649}, A110 (2021).
\bibitem[Soszy\'nski et~al.(2021)]{Soszynski2021} Soszy\'nski, I. et~al. Binarity as the origin of long secondary periods in red giant stars. \textit{Astrophys. J. Lett.} \textbf{911}, L22 (2021).
\bibitem[Decin et~al.(2025)]{Decin2025} Decin, L. et~al. Eppur si eclissa: eccentric low-mass companions and time-in-dust selection explain long secondary periods. \textit{Astron. Astrophys.} \textbf{703}, L23 (2025).
\bibitem[Skowron et~al.(2026)]{Skowron2026} Skowron, D.~M., Soszy\'nski, I., Iwanek, P. \& Ko{\l}aczek-Szyma\'nski, P.~A. Phase offsets between the minimum light and radial velocity in long secondary period stars. Preprint at \url{https://arxiv.org/abs/2611.07018} (2026).
\bibitem[Goldberg et~al.(2024)]{Goldberg2024} Goldberg, J.~A., Joyce, M. \& Moln\'ar, L. A buddy for Betelgeuse: binarity as the origin of the long secondary period in $\alpha$ Orionis. \textit{Astrophys. J.} \textbf{977}, 35 (2024).
\bibitem[MacLeod et~al.(2025)]{MacLeod2025} MacLeod, M. et~al. Radial velocity and astrometric evidence for a close companion to Betelgeuse. \textit{Astrophys. J.} \textbf{978}, 50 (2025).
\bibitem[Saio et~al.(2015)]{Saio2015} Saio, H., Wood, P.~R., Takayama, M. \& Ita, Y. Oscillatory convective modes in red giants: a possible explanation of the long secondary periods. \textit{Mon. Not. R. Astron. Soc.} \textbf{452}, 3863--3868 (2015).
\bibitem[Takayama \& Ita(2020)]{Takayama2020} Takayama, M. \& Ita, Y. Long secondary periods in luminous red giant variables. \textit{Mon. Not. R. Astron. Soc.} \textbf{492}, 1348--1362 (2020).
\bibitem[Courtney-Barrer et~al.(2026a)]{CourtneyBarrer2026a} Courtney-Barrer, B. et~al. Interferometric view into RT Pav's long secondary period: binary versus oscillatory convective modes. \textit{Astron. Astrophys.} \textbf{705}, A187 (2026).
\bibitem[Courtney-Barrer et~al.(2026b)]{CourtneyBarrer2026b} Courtney-Barrer, B., Haubois, X., Ireland, M. \& Wood, P. Harmonic phase diagnostics of long secondary periods: testing predictions of oscillatory convective dipole modes in the OGLE sample. \textit{Astron. Astrophys.} \textbf{709}, L2 (2026).
\bibitem[Gaia Collaboration et~al.(2023)]{GaiaFPR2023} Gaia Collaboration et~al. Gaia Focused Product Release: radial velocity time series of long-period variables. \textit{Astron. Astrophys.} \textbf{680}, A36 (2023).
\bibitem[Shariat et~al.(2026)]{Shariat2026} Shariat, C., El-Badry, K., MacLeod, M. \& Leiner, E. Gaia astrometry disfavors a binary origin for long secondary periods. Preprint at \url{https://arxiv.org/abs/2604.09767} (2026).
\bibitem[Iwanek et~al.(2026)]{Iwanek2026} Iwanek, P., Ko{\l}aczek-Szyma\'nski, P.~A., Skowron, D.~M., Pojma\'nski, G. \& Soszy\'nski, I. Eppur binaria non \'e esclusa: Gaia astrometry does not disfavor a binary origin for long secondary periods. Preprint at \url{https://arxiv.org/abs/2606.05292} (2026).
\bibitem[Hobbs(2026)]{Hobbs2026} Hobbs, D. ExoPlanetLab: Bayesian orbit fitting of Gaia-DR4 epoch astrometry, radial velocities and relative astrometry. Preprint at \url{https://arxiv.org/abs/2611.13770} (2026).
\bibitem[Yahalomi et~al.(2026)]{Yahalomi2026} Yahalomi, D.~A. et~al. Epoch astrometry and radial velocities jointly resolve the resoeccentric degeneracy in Gaia-4: a case study and forecast for Gaia DR4. Preprint at \url{https://arxiv.org/abs/2611.41873} (2026).
\bibitem[Mowlavi et~al.(2026)]{Mowlavi2026a} Mowlavi, N., Trabucchi, M. \& Lebzelter, T. Gaia Data Release 4: Long Period Variables. \textit{Astron. Astrophys.}, submitted (2026).
\bibitem[Chiavassa et~al.(2018)]{Chiavassa2018} Chiavassa, A., Freytag, B. \& Schultheis, M. Heading Gaia to measure atmospheric dynamics in AGB stars. \textit{Astron. Astrophys.} \textbf{617}, L1 (2018).
\bibitem[Iwanek et~al.(2025)]{Iwanek2025} Iwanek, P., Skowron, D.~M., Pojma\'nski, G. \& Soszy\'nski, I. Bright long secondary period stars for follow-up observations. \textit{Acta Astron.} \textbf{75}, 297--313 (2025).
\bibitem[Blomme et~al.(2026)]{Blomme2026} Blomme, R. et~al. Gaia Data Release 4: Epoch Radial Velocity Spectrometer spectra and radial velocities. Preprint at \url{https://arxiv.org/abs/2612.04042} (2026).
\bibitem[Sartoretti et~al.(2026)]{Sartoretti2026} Sartoretti, P. et~al. Gaia Data Release 4. Derivation and publication of the RVS data products. Preprint at \url{https://arxiv.org/abs/2612.05093} (2026).
\bibitem[Arenou et~al.(2026)]{Arenou2026} Arenou, F. et~al. Gaia DR4: Astrometric Binary Processing. Preprint at \url{https://arxiv.org/abs/2612.04623} (2026).
\bibitem[Husser et~al.(2013)]{Husser2013} Husser, T.-O. et~al. A new extensive library of PHOENIX stellar atmospheres and synthetic spectra. \textit{Astron. Astrophys.} \textbf{553}, A6 (2013).
\bibitem[Lebzelter et~al.(2023)]{Lebzelter2023} Lebzelter, T. et~al. Gaia Data Release 3: the second Gaia catalogue of long-period variable candidates. \textit{Astron. Astrophys.} \textbf{674}, A15 (2023).
\bibitem[Lindegren et~al.(2021)]{Lindegren2021} Lindegren, L. et~al. Gaia Early Data Release 3: the astrometric solution. \textit{Astron. Astrophys.} \textbf{649}, A2 (2021).
\bibitem[van Leeuwen(2007)]{vanLeeuwen2007} van Leeuwen, F. Validation of the new Hipparcos reduction. \textit{Astron. Astrophys.} \textbf{474}, 653--664 (2007).
\bibitem[Kervella et~al.(2022)]{Kervella2022} Kervella, P., Arenou, F. \& Th\'evenin, F. Stellar and substellar companions from Gaia EDR3: proper-motion anomaly and resolved common proper-motion pairs. \textit{Astron. Astrophys.} \textbf{657}, A7 (2022).
\end{thebibliography}

\clearpage
\section*{Methods}

\subsection*{All-sky sample selection, accounting and selection-effect audit}

We constructed our all-sky unsaturated LPV catalogue from Gaia DR4's official \texttt{vari\_long\_\allowbreak period\_variable}\citep{Lebzelter2023,Mowlavi2026a}, \texttt{gaia\_source}, \texttt{all\_source\_\allowbreak astrometry}, \texttt{nss\_two\_\allowbreak body\_orbit}, and \texttt{nss\_\allowbreak acceleration\_astro} tables via ARI TAP. Selecting luminous red giants with LPV mean magnitude $6.5 \le G_{\rm LPV} \le 9.5\,\mathrm{mag}$ (\texttt{g\_mean}, strictly below bright-star saturation), official period $250 \le P_{\rm LPV} \le 1{,}200\,\mathrm{d}$, and $G$-band amplitude consistent with semiregular/LSP giants ($0.04 \le G_{\rm amp} \le 0.58\,\mathrm{mag}$; zero Miras) yields 1,902 unbiased stars prior to spectroscopic-flag filtering (Fig.~\ref{fig:sb2}a) and 1,630 non-SB2 giants with multi-epoch RVs (Fig.~\ref{fig:sb2}c).

Within $\varpi \ge 1.0\,\mas$, the complete $G_{\rm LPV} \in [6.5, 9.5]$ parent contains $N = 344$ unsaturated giants: $N = 322$ with $N_{\rm RV} \ge 30$ and $N = 22$ ($6.4\%$) with $N_{\rm RV} < 30$. (Filtering instead on \texttt{gaia\_source.phot\_g\_mean\_mag} $\in [6.5, 9.5]$ gives $343 = 321 + 22$, differing by a single faint-boundary clean star, DR4~5825747967376297216, with $G_{\rm LPV} = 9.495$ vs.\ \texttt{phot\_g\_mean\_mag} $= 9.511$.) Applying clean single-star criteria ($\mathrm{RUWE} \le 1.4$, no \texttt{Orbital} or \texttt{JerkColour} NSS solution, \texttt{rv\_assumed\_sb2 = 0}, \texttt{blended = False}) retains $297/322$ ($92.2\%$) of the $N_{\rm RV} \ge 30$ stars. The 25 exclusions comprise 20 \texttt{JerkColour} accelerations (tracing $>5.5$-yr wide binaries), 4 official NSS \texttt{Orbital} solutions ($P_{\rm orb}/P_{\rm LPV} = 1.74, 2.58, 3.86$, and $0.72$ with uncoupled RV; 0/4 co-periodic), and 4 stars with AGIS $\mathrm{RUWE} > 1.4$ (2 overlapping \texttt{Orbital}, 1 \texttt{JerkColour}, and 1 unexplained high-RUWE star, DR4~4259268425501513472 at $\mathrm{RUWE} = 1.60$, or $0.3\%$).

To quantify selection effects directly rather than assuming exclusion neutrality, we downloaded native DR4 AF CCD astrometry and ran the identical RV-agnostic D2 mass-curve test ($M_{\rm null} = M_{\rm inj} = 64$ AR(1) trials per star at each star's empirical $\tau_{\rm emp,MLE}$) on both excluded cohorts: (i)~the 22 $N_{\rm RV} < 30$ giants (0 SB2, 0 \texttt{Orbital}, 1 \texttt{JerkColour}, 0 $\mathrm{RUWE} > 1.4$; median $G_{\rm LPV} = 8.40$ vs.\ $7.71$, median $P_{\rm LPV} = 451$ vs.\ $554\,\mathrm{d}$, median $N_{\rm RV} = 27.5$) exhibit median $\tau_{\rm emp} = 0.062\,\mas$, median $C = 0.74$ at $0.10\,\msun$ ($0.56$ at $0.08\,\msun$), and $0/22$ triggers at both $R > 10$ and $R > 100$; and (ii)~the 20 \texttt{JerkColour} giants show elevated empirical floor $\tau_{\rm emp} = 0.124\,\mas$ (IQR $0.098\text{--}0.172\,\mas$, twice the clean floor) and yield $1/20$ triggers at $R > 10$ (DR4~1891534834457937792; $\ln R_{\rm D2} = +3.25$, $\cos\theta_{12} = +0.59$, $C = 0.83$) and $0/20$ at $R > 100$. Merging all $293 + 20 + 22 = 335$ directly tested giants via an exact variable-$M_i$ Empirical-Bayes hierarchical Beta-Binomial posterior shifts 95\% upper bounds by $\le 0.46$ percentage points (Extended Data Table~1).

We fetched native AF CCD along-scan centroids from ESA's DR4 CDN (\texttt{Golden\_sample/\allowbreak Epoch\allowbreak Astrometry\allowbreak GoldenSample/}) and single-lined epoch RVs (\texttt{Spectroscopy/\allowbreak RvsEpoch\allowbreak Parameters\allowbreak Single/}) for all 309 targets (297 clean + 12 positive/negative controls), totalling 38,298 raw FoV transits and 15,783 epoch RVs. Four of the 297 clean targets (DR4~1770222795986582784, 4152672559892120064, 5827018212555215104, and 6071985864147434752) have \texttt{rv\_validity\_flag = False} on all DR4 single-lined transits and are excluded prior to modelling. The final clean cohort of $N = 293$ giants (including all $57/57$ nearby $\varpi \ge 1.5\,\mas$ stars) contains exactly 29,236 AGIS-used, unblended FoV transits (256,851 AF CCD centroids; median $N_{\rm FoV} = 91$, min 45) and 14,685 valid DR4 epoch RVs (median $N_{\rm RV} = 47$, min 30; median maximum RV phase gap $0.112$ cycles; zero sparse-RV gap-spike fallbacks). Across all 293 giants, our single-star fits reproduce official AGIS proper motions to $-0.3\,\uas\,\mathrm{yr}^{-1}$ ($\mathrm{MAD} = 4.4\,\uas\,\mathrm{yr}^{-1}$) and parallaxes to $+0.02\,\uas$ ($-0.2\,\uas$ across 297; $\mathrm{MAD} = 8.2\,\uas$).

\subsection*{FoV-correlated Student-$t$ likelihood and algebraic acceleration}

For each star's chronologically sorted AF CCD observations ($N_{\rm CCD}$ centroids grouped into $N_{\rm FoV}$ field-of-view transits), we model the along-scan centroid vector $\mathbf{y}$ using the 6-parameter Gaia astrometric design matrix $\mathbf{X}_0 = [\sin\psi, \cos\psi, p_{\rm AL}, \Delta t\sin\psi, \Delta t\cos\psi, C_{\rm AL}]$ with Gaussian pseudocolour prior $\sigma_c = 0.085\,\mu\mathrm{m}^{-1}$ and FoV-blocked covariance $\mathbf{C}_g = \mathbf{D}_g + \tau^2 \mathbf{1}\mathbf{1}^T$, where $D_{g,kk} = \sigma_{{\rm AL},gk}^2 + (0.05\,\mas)^2$ and $\tau$ is the per-FoV correlated excess noise floor\citep{Lindegren2021}. Using the exact Woodbury identity, $\mathbf{C}_g^{-1}\mathbf{v}$ and $\log|\mathbf{C}_g|$ evaluate in $\mathcal{O}(N_{\rm CCD})$ operations. To protect against non-Gaussian astrometric outliers, we maximize the exact FoV-blocked multivariate Student-$t$ ($\nu = 5$) penalized log-likelihood via iteratively reweighted least squares (IRLS),
\begin{equation}
\log L_t(\mathbf{b}) = -\frac{1}{2}\sum_{g=1}^{N_{\rm FoV}} \left[(\nu + n_g)\log\!\left(1 + \frac{Q_g(\mathbf{b})}{\nu}\right) + \log|\mathbf{C}_g|\right] - \frac{1}{2}\mathbf{b}^T \mathbf{P}_{\rm pr}\mathbf{b},
\end{equation}
where $Q_g(\mathbf{b}) = \mathbf{r}_g^T \mathbf{C}_g^{-1} \mathbf{r}_g$ and $\mathbf{r} = \mathbf{y} - \mathbf{X}\mathbf{b}$. Each star's empirical FoV excess noise floor $\tau_{\rm emp,MLE}$ is measured directly from single-star Student-$t$ FoV-mean residuals (trimmed at $3.5\,\mathrm{MAD}$), clipped to $\tau_{\rm use} \in [0.05, 0.60]\,\mas$.

For a Keplerian dark-companion orbit of known RV ephemeris $(P, e, \omega, t_p)$ and projected semimajor axis $\alpha_1 = \varpi a_1\sin i$ (fitted via gap-safe multi-start nonlinear least squares on DR4 RVs within $P_{\rm LPV} \pm 20\%$, $e \le 0.45$, $j_{\rm RV} = 0.3\,\kms$, with circular fallback if $K > 1.45\times\text{half-PTP}$), the orbital AL displacement is $\mathbf{U}\mathbf{t}_m$, where $\mathbf{U} \in \mathbb{R}^{N_{\rm CCD}\times 4}$ contains $[\cos\psi X_{\rm orb}, \sin\psi X_{\rm orb}, \cos\psi Y_{\rm orb}, \sin\psi Y_{\rm orb}]$ and $\mathbf{t}_m = (A_m, B_m, F_m, G_m)^T$ is the Thiele--Innes vector at scrambled-Sobol orientation $m \in \{1,\dots,M_{\rm dir}\}$ ($M_{\rm dir} = 512$ for calibrations, $1{,}024$ for controls; $|\cos i| \le 0.5$ edge-on or $|\cos i| \le 1$ isotropic). For the 100\% RV-agnostic companion-mass test at $P_{\rm LPV}$ ($e = 0$, $M_1 = 1.3\,\msun$), we replace $\alpha_1/\sin i$ by exact physical $a_0(m_2) = \varpi [(M_1 + m_2)(P_{\rm LPV}/\mathrm{yr})^2]^{1/3} m_2/(M_1 + m_2)$ and marginalize over a 3D scrambled-Sobol grid in $(\cos i, \Omega, \phi_0)$.

To enable $M_{\rm null} = 256$ calibration trials per star across all detectors and mass points, we exploit an exact algebraic decomposition of the Gaussian-profiled residuals $\mathbf{r}_m = \mathbf{r}_{s} - \mathbf{U}_{\rm proj}\mathbf{t}_m$ (where $\mathbf{U}_{\rm proj} = \mathbf{U} - \mathbf{X}\mathbf{H}^{-1}\mathbf{X}^T\mathbf{C}^{-1}\mathbf{U}$). For every FoV $g$,
\begin{equation}
Q_g(m) = \mathbf{r}_{s,g}^T \mathbf{C}_g^{-1}\mathbf{r}_{s,g} - 2\sum_{j=1}^4 \left(\mathbf{r}_{s,g}^T\mathbf{C}_g^{-1}\mathbf{u}_{g,j}\right) T_{j,m} + \sum_{j,k=1}^4 G_{g,jk}\,T_{j,m}T_{k,m},
\end{equation}
where $G_{g,jk} = \mathbf{u}_{g,j}^T \mathbf{C}_g^{-1}\mathbf{u}_{g,k}$ and $Q_{2,gm}$ are precomputed once per star. Evaluating 512 directions reduces to one $(N_{\rm FoV}\times 4)\times(4\times 512)$ matrix multiply ($\sim 1\,\mathrm{ms}$), followed by exact top-32 Student-$t$ IRLS refinement on all real stars (verified to $1.2\times 10^{-4}$ against full slow IRLS) and top-16 IRLS refinement whenever simulated trials fall inside threshold boundary bands ($\ln R_0 \in (0.8, 2.5)$ for $R > 10$ or $(3.2, 4.8)$ for $R > 100$).

\subsection*{Coded symmetric detectors, AR(1) nulls and off-LSP controls}

To ensure 100\% reproducible screening with zero manual target removal, we construct a pure-AL 10-column nuisance-marginalized baseline matrix
\begin{equation}
\mathbf{X}_{\rm nuis} = \left[\mathbf{X}_0,\; \tfrac{1}{2}\Delta t^2\sin\psi,\; \tfrac{1}{2}\Delta t^2\cos\psi,\; \cos\!\left(\tfrac{2\pi\Delta t}{P}\right)C_{\rm AL},\; \sin\!\left(\tfrac{2\pi\Delta t}{P}\right)C_{\rm AL}\right]
\end{equation}
with uninformative ridge precision $10^{-4}$ on the four extra columns (prior s.d.\ $100$ in natural units). Because Gaia's optical chromaticity factor $C_{\rm AL}(t)$ varies by CCD/gate/FoV orthogonally to scan angle $\psi$, harmonic dynamic chromaticity absorbs periodic colour shifts cleanly without absorbing edge-on orbital geometry. We evaluate three nested detectors symmetrically on real data and all simulations: \textbf{D0} ($\mathbf{X}_0$, $R > T$), \textbf{D1} ($\mathbf{X}_{\rm nuis}$, $R > T$), and \textbf{D2} ($\mathbf{X}_{\rm nuis}$, $R > T$, and positive split-half Thiele--Innes cosine similarity $\cos\theta_{12} = \mathbf{t}_1\cdot\mathbf{t}_2 / (\|\mathbf{t}_1\|\|\mathbf{t}_2\|) > 0$ fitted independently on $t \le t_{\rm med}$ and $t > t_{\rm med}$). For the minority of giants with $P_{\rm LPV} > 1{,}000\,\mathrm{d}$ (where each 2.75-year half spans slightly less than one full cycle), requiring $\cos\theta_{12} > 0$ lowers per-star recovery probability $C_i$; because the identical rule applies to every injected orbit, this effect propagates exactly into $C_i$ and shifts upper bounds strictly in the conservative (upward) direction.

For every star and test (full-RV edge-on, isotropic, and seven RV-agnostic masses $m_2 = 0.05$, $0.08$, $0.10$, $0.15$, $0.20$, $0.30$, and $0.50\,\msun$), we generate $M_{\rm null} = 256$ temporally correlated AR(1) red-noise null datasets ($75{,}008$ nulls per test) preserving each star's empirical FoV variance, within-FoV CCD residuals, and clamped lag-1 autocorrelation $\rho = \mathrm{clip}(\rho_{\rm lag1}, 0, 0.65)$, plus $M_{\rm inj} = 64$ paired orbit injections ($18{,}752$ per test) drawing random inclinations ($|\cos i| \le 0.5$), nodes $\Omega$, and (for fixed-$m_2$) phases $\phi_0$. In addition, we run every detector directly on unaltered Gaia DR4 AL data at four independent off-LSP periods ($[0.63, 0.77, 1.29, 1.53]\,P_{\rm LPV}$, with $\mathbf{X}_{\rm nuis}$ rebuilt at each $P_c$), yielding $4 \times 293 = 1{,}172$ real-sky background evaluations per test (9/1,172 D2 triggers at $R > 10$ across seven distinct stars and 4/1,172 at $R > 100$). A second independent set of four control periods ($[0.45, 0.55, 1.80, 2.20]\,P_{\rm LPV}$) yields 12/1,172 at $R > 10$ and 1/1,172 at $R > 100$ (pooled eight-period rates 21/2,344 = $0.90\%$ and 5/2,344 = $0.21\%$), confirming that the real-sky background is insensitive to period choice. Comparing stationary AR(1) nulls ($0.53$) against real-sky off-LSP triggers ($4.00$) at $0.08\,\msun$ exposes a low-amplitude non-Gaussian astrometric tail that is transparently bracketed by pairing both calibrations.

\subsection*{Unified hierarchical Beta-Binomial population inference}

Given binary detections $Y_i \in \{0, 1\}$ and calibration counts $k_{a,i} \sim \mathrm{Binomial}(M_{{\rm null},i}, a_i)$ and $k_{c,i} \sim \mathrm{Binomial}(M_{{\rm inj},i}, C_i)$ across $i = 1, \dots, N$, individual-star Jeffreys smoothing $\hat{a}_i = (k_{a,i} + 0.5)/(M_{\rm null} + 1)$ introduces severe positive bias whenever $M_{\rm null}$ is modest and $a_i \ll 1/M_{\rm null}$: at $M_{\rm null} = 16$ with $270/293$ zero-count stars, per-star $+0.5$ smoothing inflates $\sum_i \hat{a}_i$ from $1.56$ to $10.09$ ($6.5\times$), spuriously suppressing $f_{95}$.

We eliminate this bias with an Empirical-Bayes hierarchical Beta-Binomial model:
\begin{equation}
a_i \sim \mathrm{Beta}(\mu_a \kappa_a,\, (1 - \mu_a)\kappa_a), \qquad C_i \sim \mathrm{Beta}(\mu_c \kappa_c,\, (1 - \mu_c)\kappa_c).
\end{equation}
Maximizing the exact marginal Beta-Binomial log-likelihood over $(\mu_a, \kappa_a)$ and $(\mu_c, \kappa_c)$ shrinks zero-count stars toward the pooled population mean $\hat{\mu}_a \approx \sum k_{a,i}/\sum M_{{\rm null},i}$ rather than $0.5$, for which $\sum_i \mathbb{E}[a_i \mid k_{a,i}] = \sum_i k_{a,i}/M_{{\rm null},i}$ holds to $<1\%$ across Extended Data Table~1. This equality follows from prior anchoring and verifies code implementation rather than physical correctness; the substantive check is the eight-period off-LSP control above. Replacing per-star control counts by a single pooled rate shifts the two full-RV D2 bounds to $6.08\%$ ($R > 10$) and $3.03\%$ ($R > 100$), bracketing control-count noise. Finite-simulation uncertainty in $(a_i, C_i)$ is marginalized over $S = 200$ draws from the exact per-star Beta posteriors,
\begin{equation}
L(f) = \frac{1}{S}\sum_{s=1}^S \prod_{i=1}^N \left[a_i^{(s)} + f\left(C_i^{(s)} - a_i^{(s)}\right)\right]^{Y_i} \left[1 - a_i^{(s)} - f\left(C_i^{(s)} - a_i^{(s)}\right)\right]^{1 - Y_i},
\end{equation}
evaluated on a 5,000-point midpoint grid $f_j = (j + 0.5)/5{,}000$ under both Uniform $\mathrm{Beta}(1,1)$ and Jeffreys $\mathrm{Beta}(0.5,0.5)$ priors. For empirical off-LSP calibration, $a_i^{(s)}$ is drawn from the pooled control-period posterior $\mathrm{Beta}(K_{\rm ctrl} + 0.5,\, 4N - K_{\rm ctrl} + 0.5)$.

\subsection*{Photospheric-dipole injection stress tests and pure-dipole bounds}

To test whether a co-periodic stellar surface brightness dipole can conceal an orbiting companion or explain our astrometric non-detections, we retrieved official Gaia DR4 stellar radii from both \texttt{ApRvs} (\texttt{radius\_flame\_spec}, 252/293 stars, median $96.3\,R_\odot = 0.448\,\mathrm{AU}$, $\theta_\star = 0.556\,\mas$) and \texttt{ApXp} (\texttt{radius\_flame}, 293/293 stars, median $144.9\,R_\odot = 0.674\,\mathrm{AU}$, $\theta_\star = 0.846\,\mas$). For a uniform-disc dipole $I(\mathbf{n},t) = I_0[1 + \mathbf{d}(t)\cdot\mathbf{n}]$, projected-disc integration gives $\delta F/F = \tfrac{2}{3}d_z$ and transverse photocentre shift $|\mathbf{r}_{{\rm pc},\perp}|/R_\star = |\mathbf{d}_\perp|/[4(1+\tfrac{2}{3}d_z)] \le d_0/(4\sqrt{1 - 4d_0^2/9}) = 0.16366$ at $|d| \le d_0 = 0.6$ ($0.091\,\mas$ under \texttt{ApRvs}; $0.138\,\mas$ under \texttt{ApXp}); physically tying contrast to each star's observed $G$-band semi-amplitude ($d_{\rm phys} = \min(0.6, 1.38\,G_{\rm amp})$) yields median $|\mathbf{r}_{{\rm pc},\perp}| = 0.029\,\mas$ ($0.22\,a_0$ at $0.10\,\msun$).

We injected seven orbit-plus-dipole scenarios ($M_{\rm inj} = 64$ AR(1) trials per star across all 293 giants, scored identically with coded D2 at $m_2 = 0.10$ and $0.08\,\msun$; Extended Data Fig.~1a,b): (i)~pure orbit baseline; (ii)~unaligned $G$-tied dipole (random sky PA and phase); (iii)~unaligned full $0.16366\,R_\star$ ceiling dipole; (iv)~companion-side dust-eclipse reinforcing dipole ($+0.16366\,R_\star$ in phase with the giant's reflex displacement); (v)~adversarial $180^\circ$ anti-phase $G$-tied dipole cancelling the orbital major axis; and (vi)~unphysical adversarial $180^\circ$ anti-phase $|d|=0.6$ ceiling dipole. Separately, setting $m_2 = 0$ and scoring pure coherent transverse dipoles ($0.16366\,R_\star$ and $0.10\,R_\star$) with a dedicated dipole-scale D2 scorer ($M_{\rm null} = 128$, $M_{\rm inj} = 64$ per star) yields direct astrometric 95\% upper bounds on large-contrast transverse photospheric dipoles (Extended Data Table~1).

\subsection*{Three-band photometric phasing, molecular opacity and bright-cohort RVS checks}

We downloaded full three-band DR4 \texttt{EpochPhotometry} ($G, G_{\rm BP}, G_{\rm RP}$; 36,871 transits with $\mathrm{flux}/\sigma > 20$) for all 309 targets (293/293 clean unsaturated giants: 271 O-rich, 5 C-rich, 17 unclassified). For every star we fitted weighted two-harmonic models at $P_{\rm LPV}$ ($0.01\,\mathrm{mag}$ photometric floor, $0.3\,\kms$ RV floor) to $G(t)$, $(G_{\rm BP}-G_{\rm RP})(t)$, and valid single-lined $\mathrm{RV}(t)$, evaluating complete two-harmonic and fundamental extrema on a 2,000-point phase grid to compute circular means, resultants $R$, bootstrap 95\% CIs, and Rayleigh $p$-values for $\Delta\phi_G = (T_{G,\max} - T_{\mathrm{RV},\min})/P_{\rm LPV}$ and $\Delta\phi_{\rm col} = (T_{\mathrm{BP-RP},\max} - T_{\mathrm{RV},\min})/P_{\rm LPV}$. Coherent chromatic incidence was computed via exact analytic Gaussian marginal-likelihood Bayes factors comparing two-harmonic $(G_{\rm BP}-G_{\rm RP})(t)$ against a constant grey model at $0.02$ and $0.01\,\mathrm{mag}$ floors inside an exchangeable $\mathrm{Beta}(1,1)$ population model. Empirical chromatic slopes $\mathrm{d}(G_{\rm BP}-G_{\rm RP})/\mathrm{d}G$ and $\mathrm{d}G_{\rm BP}/\mathrm{d}G_{\rm RP}$ were fitted across simultaneous three-band transits and benchmarked against PHOENIX ($3{,}500\,\mathrm{K}$, $\log g = 0.5$, solar metallicity\citep{Husser2013}) and Planck response vectors integrated through DR4 passbands: $(-13.139, -21.945, -9.864)$ vs.\ $(-6.539, -8.043, -5.696)\,\mathrm{mag}$ per unit $\ln T$. Early- versus late-half phase drift ($N = 263$ giants with $\ge 10$ transits and $>0.7\,P_{\rm LPV}$ span per half) was calibrated against 20 Monte Carlo rigid-orbit realizations per star ($5{,}260$ draws) under both photometric noise ($0.015\,\mathrm{mag}$) and each star's full empirical residual scatter (including primary pulsations).

To connect our unsaturated all-sky results to high-SNR spectroscopy and mid-infrared diagnostics, we cross-checked the 124-star bright literature cohort\citep{Iwanek2025,Iwanek2026} (which contains $21/124$ saturated $G < 6.5$ stars, $62/124$ distant $\varpi < 1\,\mas$ stars, and 23 direct overlaps with our 293-star cohort at median $\tau_{\rm emp} = 0.060\,\mas$; Extended Data Fig.~1c). Independent nonlinear PHOENIX three-band modelling across 103 bright O-rich stars yields $96.3\%$ ($90.7\text{--}99.7\%$) coherent chromatic incidence and confirms that grey-projected thermal and extinction vectors are nearly parallel ($0.068^\circ$). In native DR4 RVS epoch spectra across the bright cohort (72 epochs for RT~Pav; 28 probability-sampled stars including 24 usable O-rich giants with six Ca\,\textsc{ii} equivalent-width and signed-asymmetry indices), RT~Pav exhibits $10.6\text{--}31.5\times$ excess Ca\,\textsc{ii} EW variance over stable comparisons, while DR4~463155671044491008 (32 three-CCD epochs; localized AllWISE $W3-W4 = 0.711\,\mathrm{mag}$ vs.\ $0.024\text{--}0.089\,\mathrm{mag}$ in 17 Spitzer/IRS M-giant templates) displays phase-locked spectral variability favouring combined atmospheric variations ($\sim 70\,\mathrm{K}$ and $\sim 1.1\,\mathrm{mag}$), with sensitivity tests showing that introducing a shared $\sigma_g = 0.10\,\mathrm{dex}$ pressure/gravity line-shape nuisance redistributes evidence between temperature and gravity directions without erasing the coherent atmospheric signal.

\subsection*{Forensic audit of the 124-source bright literature sample}

To trace why bright literature tests yield weaker constraints than our unsaturated campaign, we cross-audited all 124 published LSP giants from the union of \citet{Iwanek2025,Iwanek2026} (105 response-calibrated native AL tests; 0 guarded $R > 10$ detections; nominal isotropic $f_{95} = 22.2\%$) against Gaia DR4 astrometry, NSS, LPV, RVS, \texttt{EpochPhotometry} (1,611 transits across 14 benchmarks), \texttt{RvsEpochParametersSingle} (5,353 transits across 122 stars), \texttt{RvsEpochParametersDouble} (311 transits across all 7 SB2-flagged stars), and VizieR/Hipparcos--Gaia proper-motion anomalies\citep{vanLeeuwen2007,Kervella2022}. Five systematic biases dominate the bright baseline: (i)~sparse-RV phase-gap eccentric spikes ($N_{\rm RV} = 16\text{--}19$) inflate $a_1\sin i$ by $1.4\text{--}3.1\times$ in 3/4 top-weight stars, triggered in \#1 leader DR4~2899323552978274176 by the $-302\,\kms$ SB2 CCF alias (Fig.~\ref{fig:sb2}b); (ii)~isotropic $\cos i$ injects unphysical face-on triggers incompatible with edge-on dusty occultation ($22.2\% \to 35.6\%$, or $42.9\%$ despiked); (iii)~13 saturated bright stars ($G < 6.5$) supply $50.5\%$ of injected recoveries; (iv)~8 stars carry DR4 \texttt{JerkColour} accelerations (removing $G < 6$ and \texttt{JerkColour} leaves $N = 93$ with edge-on $f_{95} = 73.4\%$); and (v)~40/97 stars drift $>5\%$ from locked ASAS periods.

Multi-wavelength forensics resolve every standout giant in the 124-source parent, leaving zero confirmed LSP-period binaries: (a)~13/13 LSP modes in our 14-star \texttt{EpochPhotometry} benchmark follow a universal redder-when-fainter lock ($\rho > 0.7$) and $+0.30$-cycle RV--light-minimum lag, falsifying the sole official NSS \texttt{SB1} giant AX~Ind; (b)~exact 12-parameter NSS-covariance MCMC (reconstructing full Gaia DR4 upper-triangular correlation matrices) shows that both NSS \texttt{Orbital} members, HD~56159 ($P_{\rm orb} = 859\,\mathrm{d}$, $q = -0.984 \pm 0.017$) and BH~Phe ($P_{\rm orb} = 1{,}540\text{--}1{,}634\,\mathrm{d}$, zero-free-parameter EDR3 proper-motion anomaly match $\mathrm{PA} = 246^\circ$ vs.\ $230^\circ \pm 4^\circ$, full-covariance MCMC lowering tension from $9.4\sigma$ to $2.7\sigma$), are period-decoupled outer binaries; (c)~both positive-$\ln R$, high-RUWE stars are non-LSP binaries (ASAS~J102149$-$3323.7 is a $\sim 160\text{--}195\,\mas$ blue-companion VIM confirmed by UV--IR SED $\Delta\chi^2 = +124$ and diluted $\Delta G_{\rm BP}/\Delta G_{\rm RP} = 1.24$; WW~Pic is an $18\text{--}25\,\mathrm{yr}$ binary with $21.6\sigma$ Hipparcos--Gaia proper-motion anomaly and $4.5\sigma$ DR4 RV trend); and (d)~4/4 Hipparcos-matched and 5/8 total \texttt{JerkColour} stars show confirmed outer-binary RV drifts or proper-motion anomalies (led by DR4~5472156985033860224 at $12.9\sigma$ RV slope and QU~Gem at $9.3\sigma$ RV / $65.7\sigma$ PMa).

\subsection*{Data availability}
All raw observations analysed in this study are publicly available from the European Space Agency Gaia DR4 archive (\url{https://www.cosmos.esa.int/gaia}) via the ESA DR4 CDN (\texttt{EpochAstrometry\allowbreak GoldenSample}, \texttt{RvsEpochParameters\allowbreak Single}, \texttt{RvsEpochParameters\allowbreak Double}, \texttt{EpochPhotometry}, \texttt{ApRvs}, \texttt{ApXp}) and ARI TAP services, archival VizieR catalogues (Tycho-2, APASS~DR9, 2MASS, AllWISE, Hipparcos-2, WDS, VSX, Spitzer/IRS, and \citealt{Kervella2022}), and published ASAS light curves\citep{Iwanek2025,Iwanek2026}. All derived per-star tables, 256-trial hierarchical calibration outputs, off-period control tables, excluded-cohort selection audits (\texttt{JerkColour} and $N_{\rm RV}<30$), photospheric-dipole stress-test outputs, 293-star three-band radiative phase-clock tables, and Extended Data ledgers are provided in the accompanying Supplementary Data.

\subsection*{Code availability}
All Python scripts implementing the FoV-correlated Student-$t$ algebraic engine, coded symmetric detectors (D0, D1, D2), 256-trial AR(1) and off-LSP calibrations, hierarchical Beta-Binomial inference, the eight-period off-LSP cut control, the excluded-cohort selection-effect audits (\texttt{stage5\_step6}--\texttt{step8}), the photospheric-dipole stress tests and 293-star three-band radiative phasing (\texttt{stage6\_step1}--\texttt{step4}), and figure generation are included with the derived tables in the accompanying reproducibility archive. The scripts use fixed random seeds.

\subsection*{Competing interests}
The authors declare no competing interests.

\clearpage
\section*{Extended Data}

\begin{figure*}[htbp]
  \centering
  \includegraphics[width=\textwidth]{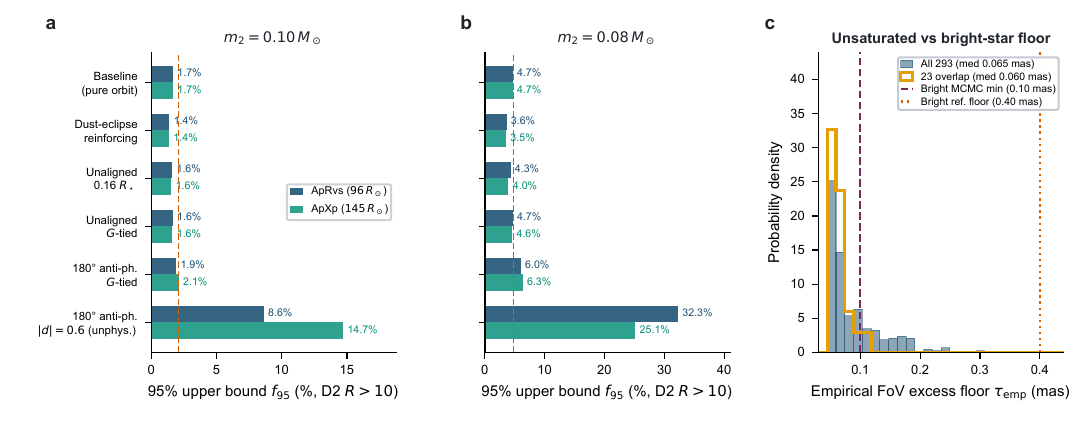}
  \caption*{\textbf{Extended Data Fig.~1 | Real-DR4-scan-law photospheric-dipole stress tests and unsaturated versus bright-star astrometric precision.} \textbf{a}, Hierarchical 95\% upper bounds $f_{95}$ ($m_2 = 0.10\,\msun$, coded D2 $R > 10$, $M_{\rm inj} = 64$ per star across 293 giants) under six injected orbit-plus-dipole scenarios using both \texttt{ApRvs} spectroscopic radii ($96\,R_\odot$, navy) and conservative \texttt{ApXp} SED radii ($145\,R_\odot$, teal). Dashed vermilion line marks the merged 335-star benchmark ($2.11\%$). Unaligned dipoles and companion-side eclipsing dust clouds tighten $f_{95}$ ($1.37\text{--}1.65\%$); even adversarial $180^\circ$ anti-phase $G$-tied dipoles retain $<1.91\text{--}2.11\%$. \textbf{b}, Identical stress test at the $0.08\,\msun$ hydrogen-burning limit (dashed line: $4.75\%$), remaining $3.55\text{--}6.33\%$ across all physically realistic regimes. \textbf{c}, Single-transit FoV excess floor $\tau_{\rm emp}$ across all 293 unsaturated giants (navy, median $0.065\,\mas$) and the 23 direct overlap stars with the 124-source bright literature cohort (amber step, median $0.060\,\mas$), both well below the $0.10\,\mas$ bright-cohort MCMC scale minimum (purple dashed) and $0.40\,\mas$ bright reference floor (vermilion dotted).}
  \label{fig:ed_dipole}
\end{figure*}

\begin{table}[htbp]
\centering
\caption*{\textbf{Extended Data Table 1 | Unified hierarchical Beta-Binomial and real-sky off-LSP calibration ledger across all 293 clean unsaturated LSP giants and the merged 335-star selection-complete cohort.} Every row reports observed coded detections $Y$, raw AR(1) expected null triggers ($\mathrm{RawN} = \sum k_{a,i}/256$, or $\sum k_{a,i}/M_{{\rm null},i}$ in the merged rows), hierarchical Beta-Binomial expected null triggers ($\mathrm{HierN} = \sum \mathbb{E}[a_i \mid k_{a,i}]$, equal to $\mathrm{RawN}$ by prior anchoring), real-sky off-LSP control-period expected background ($\mathrm{OffLSP} = K_{\rm ctrl}/4$ from 1,172 unaltered-data evaluations; specifically 9/1,172 at $R > 10$ and 4/1,172 at $R > 100$ for D2), effective calibrated sensitivity $\sum(C - a)$, and 95\% credible upper bounds $f_{95}$ under Uniform (U) and Jeffreys (J) priors for AR(1) calibration and under empirical off-LSP background calibration ($f_{95,\rm bg}$).}
\sffamily
\renewcommand{\arraystretch}{1.12}
\resizebox{\textwidth}{!}{%
\begin{tabular}{lrrrrrrrrrr}
\toprule
Detector / Mass Regime & $N$ & $Y$ & RawN & HierN & OffLSP & $\Sigma(C-a)$ & $E[f]_{\rm U}$ & $f_{95,\rm U}$ & $f_{95,\rm J}$ & $f_{95,\rm bg}$ \\
 & & & & & & & [\%] & [\%] & [\%] & [\%] \\
\midrule
\multicolumn{11}{l}{\textit{Full-RV co-periodic dark-companion tests (near-edge-on $|\cos i|\le 0.5$ unless noted):}} \\
D0 (6p blind, $R > 10$) & 293 & 8 & 0.96 & 0.96 & 3.00 & 191.1 & 3.99 & 6.71 & 6.37 & 6.05 \\
D0 (6p blind, $R > 100$) & 293 & 3 & 0.10 & 0.10 & 0.75 & 159.1 & 2.47 & 4.77 & 4.35 & 4.47 \\
D1 (10p nuis-marg, $R > 10$) & 293 & 8 & 0.67 & 0.67 & 2.75 & 183.3 & 4.29 & 7.13 & 6.79 & 6.59 \\
D1 (10p nuis-marg, $R > 100$) & 293 & 3 & 0.07 & 0.07 & -- & 149.5 & 2.58 & 5.01 & 4.57 & -- \\
\rowcolor{nahighlight}\textbf{D2 (10p nuis + split-half, $R > 10$)} & \textbf{293} & \textbf{7} & \textbf{0.62} & \textbf{0.62} & \textbf{2.25} & \textbf{179.3} & \textbf{3.83} & \textbf{6.59} & \textbf{6.21} & \textbf{6.19} \\
\rowcolor{nahighlight}\textbf{D2 (10p nuis + split-half, $R > 100$)} & \textbf{293} & \textbf{2} & \textbf{0.07} & \textbf{0.07} & \textbf{1.00} & \textbf{147.4} & \textbf{1.93} & \textbf{4.11} & \textbf{3.61} & \textbf{3.81} \\
D0 isotropic ($|\cos i|\le 1$, $R > 10$) & 293 & 5 & 0.66 & 0.66 & -- & 216.1 & 2.37 & 4.41 & 4.07 & -- \\
D2 isotropic ($|\cos i|\le 1$, $R > 10$) & 293 & 6 & 0.43 & 0.43 & -- & 209.1 & 3.02 & 5.27 & 4.95 & -- \\
Strict Seq-D ($P\ge 350\,\mathrm{d}, G_{\rm amp}\le 0.25$, D2 $R>10$) & 244 & 4 & 0.53 & 0.53 & 1.75 & 164.5 & 2.41 & 4.83 & 4.35 & 4.45 \\
Strict Seq-D ($P\ge 350\,\mathrm{d}, G_{\rm amp}\le 0.25$, D2 $R>100$) & 244 & 1 & 0.06 & 0.06 & 1.00 & 136.1 & 1.41 & 3.39 & 2.77 & 2.99 \\
Nearby subset ($\varpi \ge 1.5\,\mas$, D2 $R>10$) & 57 & 1 & 0.09 & 0.09 & 0.25 & 41.3 & 3.89 & 9.95 & 7.73 & 10.09 \\
\midrule
\multicolumn{11}{l}{\textit{100\% RV-agnostic, phase-marginalized companion-mass curve ($M_1 = 1.3\,\msun$, circular edge-on at $P_{\rm LPV}$, coded D2 $R > 10$):}} \\
$m_2 = 0.05\,\msun$ ($52\,\mjup$, mid-mass brown dwarf) & 293 & 12 & 1.02 & 1.02 & 4.75 & 127.2 & 8.86 & 13.57 & 13.15 & 11.75 \\
\rowcolor{nahighlight}\textbf{$m_2 = 0.08\,\msun$ ($84\,\mjup$, H-burning limit)} & \textbf{293} & \textbf{5} & \textbf{0.53} & \textbf{0.53} & \textbf{4.00} & \textbf{208.6} & \textbf{2.55} & \textbf{4.65} & \textbf{4.31} & \textbf{3.59} \\
\rowcolor{nahighlight}\textbf{$m_2 = 0.10\,\msun$ ($105\,\mjup$, VLM M dwarf)} & \textbf{293} & \textbf{1} & \textbf{0.30} & \textbf{0.30} & \textbf{2.75} & \textbf{233.8} & \textbf{0.58} & \textbf{1.65} & \textbf{1.17} & \textbf{1.65} \\
$m_2 = 0.15\,\msun$ ($157\,\mjup$) & 293 & 1 & 0.07 & 0.07 & 1.50 & 259.4 & 0.75 & 1.79 & 1.47 & 1.55 \\
$m_2 = 0.20\,\msun$ ($210\,\mjup$) & 293 & 1 & 0.03 & 0.03 & 0.75 & 270.9 & 0.72 & 1.73 & 1.41 & 1.57 \\
$m_2 = 0.30\,\msun$ ($314\,\mjup$) & 293 & 0 & 0.01 & 0.01 & 0.75 & 281.6 & 0.35 & 1.05 & 0.71 & 1.05 \\
$m_2 = 0.50\,\msun$ ($524\,\mjup$) & 293 & 0 & 0.00 & 0.00 & 0.25 & 288.2 & 0.34 & 1.03 & 0.69 & 1.03 \\
\midrule
\multicolumn{11}{l}{\textit{100\% RV-agnostic companion-mass comparison (coded D2 $R > 100$ and blind D0 $R > 10$):}} \\
$m_2 = 0.05\,\msun$ (D2 $R>100$) & 293 & 3 & 0.11 & 0.11 & -- & 83.3 & 4.51 & 8.83 & 8.03 & -- \\
$m_2 = 0.08\,\msun$ (D2 $R>100$) & 293 & 3 & 0.05 & 0.05 & -- & 178.8 & 2.10 & 4.15 & 3.75 & -- \\
$m_2 = 0.10\,\msun$ (D2 $R>100$) & 293 & 1 & 0.03 & 0.03 & -- & 213.1 & 0.79 & 2.03 & 1.57 & -- \\
$m_2 = 0.05\,\msun$ (D0 $R>10$, blind 6p) & 293 & 17 & 1.65 & 1.65 & 6.25 & 137.4 & 10.62 & 15.61 & 15.23 & 13.87 \\
$m_2 = 0.08\,\msun$ (D0 $R>10$, blind 6p) & 293 & 9 & 0.75 & 0.75 & 5.25 & 219.2 & 4.21 & 6.39 & 6.07 & 5.15 \\
$m_2 = 0.10\,\msun$ (D0 $R>10$, blind 6p) & 293 & 4 & 0.39 & 0.39 & 4.00 & 242.1 & 1.67 & 3.25 & 2.91 & 2.53 \\
\midrule
\multicolumn{11}{l}{\textit{Selection-effect closure: clean 293 + 20 \texttt{JerkColour} + 22 $N_{\rm RV} < 30$ (merged $N = 335$, variable-$M$ hierarchical D2):}} \\
\rowcolor{nahighlight}\textbf{$m_2 = 0.10\,\msun$ (merged 335, D2 $R>10$)} & \textbf{335} & \textbf{2} & \textbf{0.40} & \textbf{0.37} & \textbf{--} & \textbf{258.9} & \textbf{0.90} & \textbf{2.11} & \textbf{1.73} & \textbf{--} \\
$m_2 = 0.10\,\msun$ (merged 335, D2 $R>100$) & 335 & 1 & 0.04 & 0.04 & -- & 233.9 & 0.71 & 1.85 & 1.41 & -- \\
\rowcolor{nahighlight}\textbf{$m_2 = 0.08\,\msun$ (merged 335, D2 $R>10$)} & \textbf{335} & \textbf{6} & \textbf{0.62} & \textbf{0.62} & \textbf{--} & \textbf{229.1} & \textbf{2.71} & \textbf{4.75} & \textbf{4.47} & \textbf{--} \\
$m_2 = 0.08\,\msun$ (merged 335, D2 $R>100$) & 335 & 3 & 0.05 & 0.06 & -- & 193.5 & 1.95 & 3.85 & 3.47 & -- \\
\midrule
\multicolumn{11}{l}{\textit{Photospheric-dipole stress tests \& zero-companion ($m_2 = 0$) pure coherent transverse dipole bounds (293 giants, $M_{\rm null}=128, M_{\rm inj}=64$):}} \\
$m_2 = 0.10\,\msun$ + dust-eclipse dipole (\texttt{ApXp} $145\,R_\odot$, D2 $R>10$) & 293 & 1 & 0.30 & 0.30 & -- & 277.5 & -- & 1.37 & 0.95 & -- \\
$m_2 = 0.10\,\msun$ + $180^\circ$ anti-phase $G$-tied dipole (\texttt{ApXp}, D2 $R>10$) & 293 & 1 & 0.30 & 0.30 & -- & 181.1 & -- & 2.11 & 1.49 & -- \\
\rowcolor{nahighlight}\textbf{Pure transverse dipole $0.164\,R_\star$ ($|d|=0.6$, $m_2=0$, \texttt{ApXp}, $R>10$)} & \textbf{293} & \textbf{2} & \textbf{0.14} & \textbf{0.14} & \textbf{--} & \textbf{248.9} & \textbf{1.16} & \textbf{2.47} & \textbf{2.15} & \textbf{--} \\
Pure transverse dipole $0.10\,R_\star$ ($m_2=0$, \texttt{ApXp}, D2 $R>10$) & 293 & 2 & 0.14 & 0.14 & -- & 111.2 & 2.60 & 5.51 & 4.85 & -- \\
Pure transverse dipole $0.164\,R_\star$ ($m_2=0$, \texttt{ApRvs} $96\,R_\odot$, $R>100$) & 293 & 2 & 0.04 & 0.04 & -- & 155.3 & 1.86 & 3.93 & 3.47 & -- \\
\bottomrule
\end{tabular}}
\end{table}

\clearpage
\begin{table}[htbp]
\centering
\caption*{\textbf{Extended Data Table 2 | Complete coded screening ledger for all 11 giants exceeding $R > 10$ ($\ln R > 2.303$) in either D0 or D1.} All D0, D1, and D2 outcomes are generated strictly by code with zero manual exclusions. Follow-up diagnostic notes summarize independent \texttt{EpochPhotometry} (+1D VIM / +DynCol) and 2D sky-ellipse tests on the 8 D0 $R > 10$ hits.}
\sffamily
\renewcommand{\arraystretch}{1.18}
\resizebox{\textwidth}{!}{%
\begin{tabular}{llrrrrrrrcp{5.8cm}}
\toprule
Gaia DR4 source ID & Name & $G$ & $\varpi$ & $N_{\rm FoV}$ & $P_{\rm fit}$ & $K_{\rm fit}$ & $\ln R_{\rm D0}$ & $\ln R_{\rm D1}$ & $\cos\theta_{12}$ & Coded D2 / Follow-up diagnostic \\
 & & [mag] & [mas] & & [d] & [$\kms$] & & & (D1) & \\
\midrule
\rowcolor{nahighlight}\textbf{5642372002180262272} & \textbf{NSV~4230} & \textbf{7.57} & \textbf{1.453} & \textbf{284} & \textbf{327.8} & \textbf{2.71} & \textbf{$+$18.33} & \textbf{$+$18.37} & \textbf{$+$0.86} & \textbf{Pass $R>100$; 2D ellipse $p=3.1\times 10^{-6}$, $K_s-W4=+3.12$} \\
6419982943581529216 & J190127 & 8.04 & 1.003 & 135 & 361.9 & 2.04 & $+$10.74 & $+$10.30 & $-$0.75 & Fail D2 (split-half inversion; 1-yr chromatic alias) \\
2940296888148300672 & J063427 & 8.16 & 1.003 & 140 & 789.2 & 1.37 & $+$7.80 & $+$6.48 & $+$0.74 & Pass $R>100$; follow-up 1D VIM drops $\ln R \to +1.12$ \\
5915247973343076096 & -- & 7.30 & 1.288 & 110 & 759.8 & 1.58 & $+$2.15 & $+$4.56 & $+$0.70 & Pass $R>10$ only (D0 $< \ln 10$; $a_0 = 0.075\,\mas$) \\
3021202698929584256 & J060201 & 7.70 & 1.182 & 92 & 403.9 & 2.16 & $+$3.08 & $+$3.37 & $+$0.74 & Pass $R>10$ only (near 1-yr; $3.9\sigma$ RV slope) \\
5903493094528254592 & -- & 8.02 & 1.041 & 101 & 574.2 & 1.62 & $+$1.70 & $+$3.10 & $+$0.28 & Pass $R>10$ only (D0 $< \ln 10$; NSS Pulsation) \\
940288020360625664 & AG~Gem & 7.60 & 1.764 & 86 & 274.1 & 1.50 & $+$2.49 & $+$2.96 & $+$0.14 & Pass $R>10$ only; follow-up 1D VIM $\to +0.04$ \\
287913858539519488 & -- & 7.83 & 1.358 & 127 & 1152.4 & 1.05 & $+$1.34 & $+$2.39 & $+$0.50 & Pass $R>10$ only (D0 $< \ln 10$; borderline) \\
205469246874812800 & -- & 8.02 & 1.024 & 70 & 933.9 & 1.92 & $+$2.32 & $+$2.11 & $+$0.75 & Fail D1/D2 (borderline D0; small nuisance $\Delta\chi^2$) \\
6724083808033748736 & J181122 & 8.07 & 1.196 & 69 & 633.6 & 1.90 & $+$2.76 & $+$0.86 & $+$0.33 & Fail D1/D2 (chromaticity $\Delta\chi^2 = 33.5$) \\
258988559475059712 & V420~Per & 8.17 & 1.038 & 64 & 972.9 & 0.87 & $+$2.37 & $-$1.14 & $-$0.14 & Fail D1/D2 (wide-binary acc; $4.7\sigma$ RV slope) \\
\bottomrule
\end{tabular}}
\end{table}

\end{document}